\documentclass[aps,prl,twocolumn,10pt]{revtex4-2}

\usepackage{mathrsfs}
\usepackage{bbm}
\usepackage{amsmath}
\usepackage{amssymb}
\usepackage{amsthm}
\usepackage{graphicx}
\usepackage{MnSymbol}
\usepackage{mathtools}
\usepackage[italicdiff]{physics}
\usepackage{dsfont}
\usepackage{bbold}

\makeatletter
\usepackage{hyperref}
\usepackage{color}
\definecolor{supcol}{RGB}{10,50,180}
\definecolor{eqcol}{RGB}{220,10,100}
\hypersetup{
	colorlinks,
	citecolor=supcol,
	linkcolor=eqcol,
	urlcolor=supcol
}

\allowdisplaybreaks

\newcommand{\mca}{\mathcal}

\newcommand{\mrm}{\mathrm}

\newcommand{\sectionprl}[1]{{\em #1}\/---}

\newcommand{\citeadd}[1]{\textcolor{red}{[ref.\ to be added]}}

\begin{document}
\title{Thermodynamics of Quantum Information Flows at Arbitrary Coupling}

\author{Ryotaro Honma}
\email{ryotaro.honma@yukawa.kyoto-u.ac.jp}
\affiliation{Center for Gravitational Physics and Quantum Information, Yukawa Institute for Theoretical Physics, Kyoto University, Kitashirakawa Oiwakecho, Sakyo-ku, Kyoto 606-8502, Japan}

\author{Tan Van Vu}
\email{tan.vu@yukawa.kyoto-u.ac.jp}
\affiliation{Center for Gravitational Physics and Quantum Information, Yukawa Institute for Theoretical Physics, Kyoto University, Kitashirakawa Oiwakecho, Sakyo-ku, Kyoto 606-8502, Japan}

\date{\today}

\begin{abstract}
The second law of thermodynamics constrains physical processes through the nonnegativity of entropy production.
For bipartite systems operating as autonomous Maxwell demons, subsystem second laws that incorporate information flow have been established, but only for Markovian dynamics.
Here we derive a finite-time second law for generic bipartite quantum systems that interact with environments of arbitrary size at arbitrary coupling strengths.
By decomposing the total entropy production into two nonnegative parts, one for each subsystem, we show that the entropy production of each subsystem is bounded from below by a generalized information flow that incorporates both system--bath and bath--bath correlations.
This second law reduces to the known subsystem second laws for bipartite Markovian dynamics in the Markovian limit and naturally extends to multipartite systems.
As an application, we numerically analyze an autonomous quantum heat engine that is coupled to single-qubit baths and delivers work to a qubit.
Its conventional efficiency exceeds the Carnot efficiency, an apparent violation that is resolved once the information flow is taken into account.
Our results establish a thermodynamic framework for information engines operating beyond the weak-coupling and Markovian regime.
\end{abstract}

\maketitle

\sectionprl{Introduction}The second law of thermodynamics, expressed as the nonnegativity of entropy production, imposes universal limits on thermodynamically feasible operations, ranging from the efficiency of heat engines to the thermodynamic cost of information processing~\cite{Landauer.1961.JRD,Bennett.1982.IJTP}.
Stochastic and quantum thermodynamics have extended the second law to small systems far from equilibrium~\cite{Seifert.2012.RPP,Goold.2016.JPA,Landi.2021.RMP,QTRoadmap.2026.QST}; for classical Markov jump processes and quantum Gorini--Kossakowski--Sudarshan--Lindblad (GKSL) master equations~\cite{Gorini.1976.JMP,Lindblad.1976.CMP}, it takes the form of a nonnegative entropy production rate~\cite{Schnakenberg.1976.RMP,Spohn.1978.JMP,Alicki.1979.JPA}.

Many systems of interest, such as autonomous thermal machines and sensors, consist of interacting subsystems, each in contact with its own bath.
For such systems, it is natural to examine the thermodynamics of each subsystem rather than that of the system as a whole, because each subsystem plays a distinct functional role.
The entropy production of a subsystem---the sum of the entropy changes of the subsystem and its bath---can then become negative, in apparent violation of the second law.
This apparent violation is understood by viewing the system as an autonomous Maxwell demon~\cite{Maruyama.2009.RMP,Parrondo.2015.NP,Sagawa.2012.PRL,Mandal.2013.PRL,Ptaszynski.2018.PRE,Strasberg.2017.PRX}: one subsystem acts as a demon on the others through their interaction, giving rise to an information flow between them~\cite{Allahverdyan.2009.JSM,Horowitz.2014.PRX,Hartich.2014.JSM,Barato.2014.PRL,Chetrite.2019.JSM}.
Once this information flow is subtracted from the entropy production of each subsystem, the second law is restored at the subsystem level.
Such subsystem second laws have been established for classical bipartite and multipartite Markov jump processes~\cite{Horowitz.2014.PRX,Horowitz.2014.NJP,Hartich.2014.JSM,Diana.2014.JSM,Horowitz.2015.JSM} and for quantum GKSL master equations~\cite{Ptaszynski.2019.PRL.QIF}, and they provide a basis for analyzing thermal machines driven by autonomous information processing~\cite{Strasberg.2013.PRL,Leighton.2023.PRL,Tanogami.2023.PRR,Xia.2024.PRE,Kamijima.2025.PRR,Maekawa.2026.PRR,Chen2026,Honma.2026.PRA,Oki.2026.arxiv}.
However, all these results rely on Markovian approximations and are therefore limited to weak coupling and negligible memory effects.

Going beyond this regime is important because strong coupling, finite-size baths~\cite{Riera-Campeny.2021.PRXQuantum}, and memory effects~\cite{Vega.2017.RMP} are common in nanoscale quantum devices~\cite{Benenti.2017.PR,QTRoadmap.2026.QST} and can substantially affect the performance of quantum heat engines~\cite{Strasberg.2016.NJP,Newman.2017.PRE,Ptaszynski.2022.PRE}.
These effects can even render the total entropy production rate negative~\cite{Pezzutto.2016.NJP,Strasberg.2019.PRE,Rivas.2020.PRL}.
For a single open system, the second law has nevertheless been extended beyond the weak-coupling and Markovian regime in both classical and quantum settings, using, for instance, the Hamiltonian of mean force~\cite{Seifert.2016.PRL,Jarzynski.2017.PRX,Talkner.2020.RMP,Trushechkin.2022.AVS}, the reduced system dynamics~\cite{Rivas.2020.PRL,Colla.2022.PRA}, the reaction-coordinate mapping~\cite{Strasberg.2016.NJP,AntoSztrikacs.2023.PRXQ,Gonzalez.2026.PRXQ}, Markovian embeddings~\cite{Brenes.2020.PRX,Lacerda.2024.PRE,Funo2026}, and a formulation that expresses the total entropy production as a quantum relative entropy~\cite{Esposito.2010.NJP,Reeb.2014.NJP,Ptaszynski.2019.PRL}.
For interacting subsystems beyond this regime~\cite{Strasberg.2018.PRB,Seshadri.2021.PRB}, however, it remains unclear whether each subsystem obeys a second law and what qualifies as the information flow.
The total entropy production can be decomposed among the subsystems in many ways, but a physically meaningful split should yield nonnegative parts whose information flows reduce to the known ones in the Markovian limit~\cite{Ptaszynski.2019.PRL.QIF}.
Identifying such a decomposition requires a new framework that properly incorporates the correlations among the subsystems and their baths.

In this Letter, we bridge this gap by identifying a generalized information flow and deriving a finite-time subsystem second law for interacting quantum subsystems, each coupled with arbitrary strength to its own bath of arbitrary size.
Our second law rests only on the assumptions underlying the relative-entropy formulation for a single open system~\cite{Esposito.2010.NJP,Reeb.2014.NJP}: unitary dynamics of the entire system and initially canonical baths that are uncorrelated with the subsystems and with each other.
In the Markovian limit realized by collision models~\cite{Chiara.2018.NJP,Ciccarello.2022.PR}, it reduces to the subsystem second law for GKSL master equations~\cite{Ptaszynski.2019.PRL.QIF} and, in the further classical limit, to that for bipartite Markov jump processes~\cite{Horowitz.2014.PRX}.
Beyond this limit, the generalized information flow acquires a new ingredient: in addition to correlations between the subsystems and the baths, it involves correlations between the baths themselves, which vanish in the Markovian limit and thus have no counterpart in previous theories.
We illustrate our results with an autonomous quantum heat engine in which a three-level system does work on a qubit and each bath consists of a single qubit, far from the regime where Markovian approximations apply.

\sectionprl{Setup}We consider two interacting quantum subsystems $X$ and $Y$ in contact with baths $B_X$ and $B_Y$, respectively.
The Hamiltonian of the entire system is
\begin{equation}\label{eq:main.setup.Hamiltonian}
  H= H_X+H_Y+H_{XY}+V_X+H_{B_X}+V_Y+H_{B_Y}.
\end{equation}
Here, $H_A$ ($A=X,Y,B_X,B_Y$) is the Hamiltonian of $A$ acting on its Hilbert space $\mca{H}_A$, $H_{XY}$ is the interaction between $X$ and $Y$, and $V_\nu$ ($\nu=X,Y$) is the interaction between bath $B_\nu$ and the subsystems.
The subsystem terms $H_X$, $H_Y$, and $H_{XY}$ and the interactions $V_X$ and $V_Y$ may depend on time, whereas the bath Hamiltonians $H_{B_X}$ and $H_{B_Y}$ are time independent.
For simplicity, we assume that $B_{X}$ ($B_Y$) interacts only with $X$ ($Y$); as discussed below, however, our main result holds without this assumption.
Each bath $B_\nu$ may also be a composite of multiple baths, $B_\nu=B_\nu^1 B_\nu^2\dots$, that do not interact directly with each other.
We set $\hbar=k_{\mrm{B}}=1$ throughout this Letter.

The entire system is initially in the state
\begin{equation}\label{eq:main.setup.init}
  \rho(0)=\rho_{XY}(0)\otimes\pi_{B_X}\otimes\pi_{B_Y},
\end{equation}
where the state of the subsystems, $\rho_{XY}(0)$, is arbitrary and may contain correlations between $X$ and $Y$.
In contrast, each bath is uncorrelated with the subsystems and with the other bath and is in the canonical state $\pi_{B_\nu}\coloneqq e^{-\beta_\nu H_{B_\nu}}/Z_{B_\nu}$, where $\beta_\nu$ is the inverse temperature and $Z_{B_\nu}\coloneqq \tr_{B_\nu}[e^{-\beta_\nu H_{B_\nu}}]$ is the partition function.
For a composite bath, each $B_\nu^k$ is in the canonical state $\pi_{B_\nu^k}$ at inverse temperature $\beta_\nu^k$, and $\pi_{B_\nu}\coloneqq\bigotimes_k\pi_{B_\nu^k}$.
The entire system evolves unitarily for a time $\tau$ according to the von Neumann equation
\begin{equation}\label{eq:main.setup.evol}
  \dot{\rho}(t)=-i[H(t),\rho(t)].
\end{equation}
Hereafter, we denote the reduced state of any part $A$ of the entire system at time $t$ by $\rho_A(t)\coloneqq \tr_{\bar{A}}[\rho (t)]$, where $\tr_{\bar{A}}$ is the partial trace over all systems other than $A$.

We now introduce the information-theoretic quantities used throughout this Letter.
The von Neumann entropy of $A$ at time $t$ is $S_t(A)\coloneqq -\tr_A[\rho_A(t)\ln\rho_A(t)]$, and its change is $\Delta S(A)\coloneqq S_\tau (A)-S_0 (A)$.
The mutual information is $I_t(A:B)\coloneqq S_t(A)+S_t(B)-S_t(AB)$, its change is $\Delta I(A:B)\coloneqq I_\tau(A:B)-I_0(A:B)$, and the conditional mutual information is defined as
\begin{equation}\label{eq:CMI.def}
  I_t(A:B|C)\coloneqq S_t(AC)+S_t(BC)-S_t(C)-S_t(ABC).
\end{equation}
Strong subadditivity ensures $I_t(A:B|C)\ge 0$, and the chain rule $I_t(A:BC)=I_t(A:C)+I_t(A:B|C)$ holds.
Furthermore, $D(\rho\|\sigma)\coloneqq \tr[\rho (\ln \rho-\ln \sigma)]\ge 0$ denotes the quantum relative entropy.

We define the heat flowing into bath $B_\nu$ as the energy change of the bath~\cite{Esposito.2010.NJP},
\begin{equation}\label{eq:heat.def}
  Q_\nu\coloneqq \tr_{B_\nu}[(\rho_{B_\nu}(\tau)-\pi_{B_\nu})H_{B_\nu}],
\end{equation}
and the corresponding entropy change of the bath as $\Delta S_\nu^{\mrm{bath}}\coloneqq\beta_\nu Q_\nu$ (for a composite bath, $\Delta S_\nu^{\mrm{bath}}\coloneqq\sum_k\beta_\nu^k Q_\nu^k$, where $Q_\nu^k$ is the heat flowing into $B_\nu^k$).
The total entropy production can then be written as \cite{Esposito.2010.NJP}
\begin{align}\label{eq:main.setup.totSL}
  \Sigma_{\mrm{tot}}&\coloneqq \Delta S(XY)+\Delta S_{X}^{\mrm{bath}}+\Delta S_{Y}^{\mrm{bath}}\notag\\
  &=D(\rho_{XYB_X B_Y}(\tau)\|\rho_{XY}(\tau)\otimes\pi_{B_X}\otimes\pi_{B_Y})\ge 0.
\end{align}
The second line follows from the initial state~\eqref{eq:main.setup.init} and the conservation of the total entropy under unitary evolution, $S_\tau(XYB_XB_Y)=S_0(XYB_XB_Y)$.
The inequality $\Sigma_{\mrm{tot}}\ge 0$ follows from the nonnegativity of the quantum relative entropy and holds irrespective of the coupling strength, the bath size, and the duration $\tau$~\cite{Esposito.2010.NJP,Reeb.2014.NJP}.

\sectionprl{Main results}Let $\sigma_\nu \coloneqq\Delta S(\nu)+\Delta S_\nu^{\mrm{bath}}$ ($\nu=X,Y$) denote the thermodynamic entropy production of subsystem $\nu$.
Our main result is a subsystem second law stating that the quantity $\Sigma_\nu$, obtained by subtracting a generalized information flow $\Delta I_\nu$ from $\sigma_\nu$, is nonnegative:
\begin{equation}\label{eq:main.result1}
  \begin{aligned}
    \Sigma_X&\coloneqq \Delta S(X) +\Delta S^{\mrm{bath}}_X-\Delta I_X\ge 0,\\
    \Sigma_Y&\coloneqq \Delta S(Y) +\Delta S^{\mrm{bath}}_Y-\Delta I_Y\ge 0.
  \end{aligned}
\end{equation}
Here, the information flows are defined as
\begin{equation}\label{eq:IF.def}
  \begin{aligned}
    \Delta I_X &\coloneqq \Delta S(XB_X)-I_\tau (B_X:Y|X)-\frac{1}{2}I_\tau (B_X:B_Y|XY),\\
    \Delta I_Y &\coloneqq \Delta S(YB_Y)-I_\tau (B_Y:X|Y)-\frac{1}{2}I_\tau (B_X:B_Y|XY).
  \end{aligned}
\end{equation}
This definition admits a transparent interpretation.
Because the entire system evolves unitarily, the entropy changes of $XB_X$ and $YB_Y$ add up to the correlation built up between them, $\Delta S(XB_X)+\Delta S(YB_Y)=\Delta I(XB_X:YB_Y)$, which decomposes by the chain rule as
\begin{equation}\label{eq:corr.decomp}
\begin{aligned}
  \Delta I(XB_X:YB_Y)&=\Delta I(X:Y)+I_\tau(B_X:Y|X)\\
  &+I_\tau(B_Y:X|Y)+I_\tau(B_X:B_Y|XY).
\end{aligned}
\end{equation}
The information flow $\Delta I_X$ is obtained from $\Delta S(XB_X)$ by removing the correlations that involve the bath $B_X$, namely, its correlation with $Y$ and its share of the correlation between the two baths; the latter involves both baths on an equal footing and is therefore divided equally between $X$ and $Y$.
What remains is the contribution of $X$ to the change in the correlation between $X$ and $Y$.

Summing $\Sigma_\nu$ and $\Delta I_\nu$ over the subsystems yields
\begin{equation}\label{eq:additivity}
  \Sigma_{\mrm{tot}}=\Sigma_X+\Sigma_Y,\qquad
  \Delta I_X+\Delta I_Y=\Delta I(X:Y).
\end{equation}
Our main result thus decomposes the total entropy production into two nonnegative contributions, one for each subsystem, while $\Delta I_X$ and $\Delta I_Y$ split the change in the mutual information between the subsystems. This sum rule, together with the reduction to the known information flows in the Markovian limit shown below, justifies interpreting $\Delta I_\nu$ as the information flow accumulated over $[0,\tau]$.
Equation~\eqref{eq:main.result1} can be rewritten as $\sigma_\nu\ge\Delta I_\nu$: the entropy production of $\nu$ is bounded from below by the information flow and can become negative only when $\Delta I_\nu<0$. A negative $\Delta I_X$ can be interpreted as $X$ consuming its correlation with $Y$; if $\Delta I(X:Y)\ge 0$, as for initially uncorrelated subsystems, Eq.~\eqref{eq:additivity} then implies $\Delta I_Y>0$. That is, $Y$ acquires information about $X$, which $X$ exploits, so that $Y$ acts as a Maxwell demon on $X$.

The nonnegativity in Eq.~\eqref{eq:main.result1} follows from the fact that $\Sigma_X$ can be written as the sum of two nonnegative terms,
\begin{equation}\label{eq:SigmaX.decomp}
  \Sigma_X=D(\rho_{XYB_X}(\tau)\|\rho_{XY}(\tau)\otimes \pi_{B_X})+\frac{1}{2}I_\tau(B_X:B_Y|XY),
\end{equation}
and similarly for $\Sigma_Y$ (see Appendix~A for the derivation).
The first term has the similar form as the total entropy production~\eqref{eq:main.setup.totSL} of $XY$ coupled to $B_X$ alone, i.e., in the absence of $B_Y$.
The derivation uses only the initial state~\eqref{eq:main.setup.init} and the unitarity of the dynamics of the entire system, not the specific form of the interactions.
Therefore, Eq.~\eqref{eq:main.result1} holds for any system--bath coupling strength, bath size, and time $\tau$, and even when the bath $B_X$ interacts simultaneously with both $X$ and $Y$, i.e., when $V_X$ acts on $XYB_X$.
The structure of the Hamiltonian~\eqref{eq:main.setup.Hamiltonian} enters only through the physical interpretation of $\Sigma_X$ and $\Sigma_Y$ as the entropy productions attributed to the respective subsystems.

We now show that our result contains the known subsystem second laws as special cases.
Collision models reproduce GKSL master equations in the short-time limit $h\to0$, where $h$ is the collision time and the interaction strength is scaled as $1/\sqrt{h}$~\cite{Chiara.2018.NJP,Ciccarello.2022.PR}.
To obtain the information flow rate, it suffices to consider a single collision, in which $XY$ interacts with fresh bath units $B_X$ and $B_Y$ prepared in $\pi_{B_X}\otimes\pi_{B_Y}$; this is a special case of our setup with $\tau=h$, and the time evolution is given by the unitary operator
\begin{align}\label{eq:GKSL.unitary}
  U&=\exp[-iH_0 h-i\sqrt{h}(V_{X}+V_{Y})],\\
  H_0&\coloneqq H_X+H_Y+H_{XY}+H_{B_X}+H_{B_Y}.
\end{align}
Writing $H_{B_\nu}=\sum_k \epsilon_k^\nu \dyad{k}_{B_\nu}$ and $\pi_{B_\nu}=\sum_k p_k^\nu \dyad{k}_{B_\nu}$ with $p_k^\nu=e^{-\beta_\nu \epsilon_k^\nu}/Z_{B_\nu}$ ($\nu=X,Y$), we define the jump operators $L_{kk'}^\nu \coloneqq \sqrt{p_{k'}^\nu}\mel{k}{V_\nu}{k'}_{B_\nu}$, which satisfy the local detailed balance condition $L_{kk'}^\nu=(L_{k'k}^\nu)^\dagger e^{-\beta_\nu (\epsilon_{k'}^\nu-\epsilon_k^\nu)/2}$.
In the limit $h\to0$ and under the centering condition $\tr_{B_\nu}(V_\nu\pi_{B_\nu})=0$, the reduced state $\rho_{XY}(t)$ then obeys the bipartite GKSL master equation
\begin{align}\label{eq:GKSL.evol}
  \dot{\rho}_{XY}(t)&=-i[H_X+H_Y+H_{XY},\rho_{XY}(t)]\notag\\
  &\quad+\sum_{\nu=X,Y} \sum_{k,k'}\mca{D}[L_{kk'}^\nu]\rho_{XY}(t),
\end{align}
where $\mca{D}[L]\circ \coloneqq L \circ L^\dagger -\{L^\dagger L, \circ\}/2$ denotes the dissipator.
For this GKSL master equation, the information flow defined in Ref.~\cite{Ptaszynski.2019.PRL.QIF} reads $\dot{I}_\nu=\dot{S}(\nu)+ \sum_{k,k'}\tr_{XY}\{\mca{D}[L_{kk'}^\nu]\rho_{XY}(t)\ln \rho_{XY}(t)\}$, where $\dot{S}(\nu)\coloneqq d S_t(\nu)/dt$.
Over a single collision, $\Delta S(XB_X)-I_h(B_X:Y|X)=\dot{I}_X h+O(h^{3/2})$ reproduces this information flow, whereas the conditional mutual information between the baths is of higher order, $I_h(B_X:B_Y|XY)=O(h^{3/2})$; hence, $\Delta I_X=\dot{I}_X h+O(h^{3/2})$ (see Appendix~B).
Here, we have assumed that $\rho_{XY}$ has full-rank, so that $[S_h (XY)-S_0(XY)]/h$ remains finite as $h\to 0$.
Therefore, Eq.~\eqref{eq:main.result1} contains the subsystem second law for bipartite GKSL master equations~\cite{Ptaszynski.2019.PRL.QIF} as a special case.
The latter, in turn, reduces to the subsystem second law for bipartite classical Markov jump processes~\cite{Horowitz.2014.PRX} in the classical limit~\cite{Ptaszynski.2019.PRL.QIF}.
Because the transition rates of $X$ in a classical bipartite process generally depend on the state of $Y$, this limit requires baths that interact simultaneously with both $X$ and $Y$.
As discussed above, Eq.~\eqref{eq:main.result1} holds in this case as well, and the derivation in Appendix~B also covers this case; hence, $\Delta I_X$ coincides with the information flow of Ref.~\cite{Horowitz.2014.PRX} in the classical bipartite limit.
Our result thus encompasses the existing subsystem second laws for bipartite systems and extends them to strong coupling and finite-size baths.

\begin{figure*}[t]
  \centering
  \includegraphics[width=\linewidth]{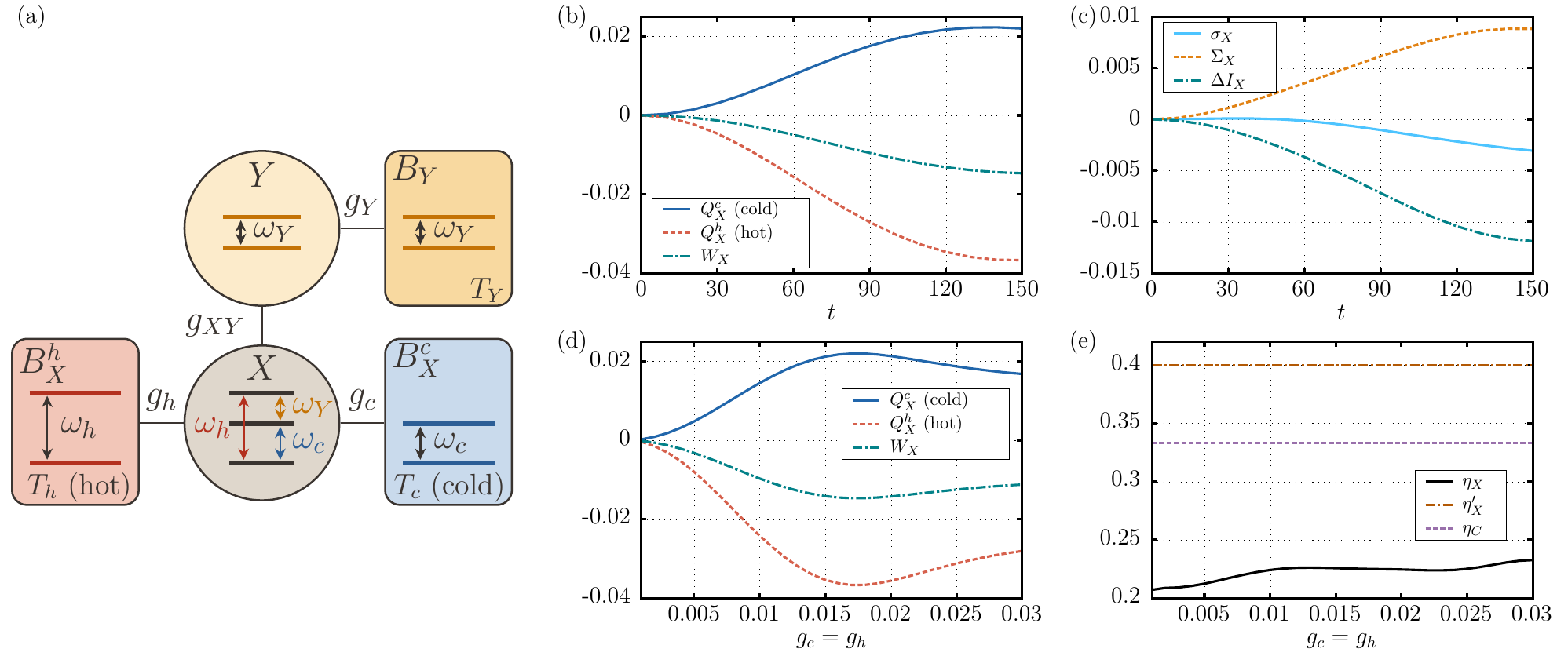}
  \caption{(a) Schematic of the model, in which a three-level heat engine $X$ does work on a qubit $Y$. The engine $X$ is in contact with the hot bath $B_X^h$ and the cold bath $B_X^c$, and the qubit $Y$ is in contact with the bath $B_Y$; each bath is a single qubit.
  (b)--(e) Numerical results for $\omega_c=0.6$, $\omega_h=1$, $\omega_Y=\omega_h-\omega_c=0.4$, $g_{XY}=0.02$, $g_Y=0.001$, $T_c=0.8$, $T_h=1.2$, $T_Y=1$, and cycle time $\tau=150$; in (b) and (c), $g_c=g_h=(\sqrt{3}/2)g_{XY}$.
  Time evolution of (b) the heat flowing into $B_X^c$ and $B_X^h$ and the work $W_X$, and (c) $\sigma_X$, $\Sigma_X$, and $\Delta I_X$.
  Dependence of (d) the heat and work per cycle and (e) the efficiencies $\eta_X\,(\le\eta_C)$ and $\eta_X'$, together with the Carnot efficiency $\eta_C$, on $g\coloneqq g_c=g_h$.}\label{fig:numerics}
\end{figure*}

Our main result also extends to $M$-partite systems, in which subsystems $X_1,\dots,X_M$ are in contact with baths $B_1,\dots,B_M$, respectively.
For the Hamiltonian $H=H_{X_1\dots X_M}+\sum_{n=1}^M (H_{X_n}+V_{n}+H_{B_n})$, where $H_{X_1\dots X_M}$ describes the interactions among the subsystems and $V_n$ is the interaction between $X_n$ and $B_n$, and for an initial product state analogous to Eq.~\eqref{eq:main.setup.init}, the total entropy production can be decomposed as $\Sigma_{\mrm{tot}}=\sum_{n=1}^M \Sigma_n$, where
\begin{align}\label{eq:main.result3}
  \Sigma_n&\coloneqq \Delta S(X_n)+\Delta S_n^{\mrm{bath}} -\Delta I_n\geq 0,\\
  \Delta I_n&\coloneqq \Delta S(X_nB_n)-
  I_\tau(B_n:X_{\setminus n}|X_n)\notag\\
  &\quad-\frac{1}{M}I_\tau(B_1:\dots :B_M|\mathcal{X})\label{eq:IF.def.M}
\end{align}
for each subsystem $X_n$.
Here, $X_{\setminus n}$ denotes the subsystems other than $X_n$, $\mathcal{X}\coloneqq X_1\dots X_M$, and $I_t(B_1:\dots :B_M|\mathcal{X})\coloneqq \sum_{n=1}^M [S_t(\mathcal{X}B_n)-S_t(\mathcal{X})]-[S_t(\mathcal{X}B_1\dots B_M)- S_t(\mathcal{X})]\ge0$ is the conditional multipartite mutual information; the proofs are given in the Supplemental Material (SM)~\cite{Supp.PhysRev}.
For $M=2$, Eq.~\eqref{eq:main.result3} reduces to Eq.~\eqref{eq:main.result1}.
In general, $\sum_{n=1}^M\Delta I_n$ equals the change in the multipartite mutual information $I_t(X_1:\dots:X_M)\coloneqq\sum_{n=1}^MS_t(X_n)-S_t(\mathcal{X})$, and in the Markovian limit, Eq.~\eqref{eq:main.result3} reproduces the subsystem second law for $M$-partite GKSL master equations~\cite{Ptaszynski.2019.PRL.QIF}.

\sectionprl{Example}We illustrate our results with an autonomous quantum heat engine that does work on a qubit [Fig.~\ref{fig:numerics}(a)].
The engine $X$, a three-level system, is in contact with a hot bath $B_X^h$ and a cold bath $B_X^c$ ($B_X=B_X^hB_X^c$), and $Y$ is in contact with a bath $B_Y$; all systems other than $X$ are qubits.
The Hamiltonian is time-independent and given by
\begin{equation}\label{eq:ex.H}
  \begin{gathered}
    H_X=\omega_c\dyad{1}+\omega_h\dyad{2},\; H_Y=\frac{\omega_Y}{2}\sigma_z^Y,\\
    H_{XY}=g_{XY}\qty(\dyad{1}{2}_X\sigma_+^Y+{\rm h.c.}),\;    V_Y=g_Y\qty(\sigma_+^Y\sigma_-^{B_Y}+{\rm h.c.}),\\
    V_X^h=g_h\qty(\dyad{2}{0}_X\sigma_-^{B_X^h}+{\rm h.c.}),\;
    V_X^c=g_c\qty(\dyad{0}{1}_X\sigma_+^{B_X^c}+{\rm h.c.}),\\
    H_{B_X^h}=\frac{\omega_h}{2}\sigma_z^{B_X^h},\; H_{B_X^c}=\frac{\omega_c}{2}\sigma_z^{B_X^c},\; H_{B_Y}=\frac{\omega_Y}{2}\sigma_z^{B_Y},
  \end{gathered}
\end{equation}
where $\sigma_{x,y,z}^\nu$ are the Pauli matrices acting on qubit $\nu$ and $\sigma_{\pm}^\nu\coloneqq(\sigma_{x}^\nu\pm i\sigma_{y}^\nu)/2$.
Here, $\omega_c$ and $\omega_h$ ($\omega_h>\omega_c>0$) are the energies of levels $\ket1$ and $\ket2$ of $X$, respectively, $\omega_Y=\omega_h-\omega_c$ makes all the interactions resonant, and $g_{XY}$, $g_h$, $g_c$, and $g_Y$ are coupling strengths.
We also write $V_X\coloneqq V_X^h+V_X^c$ and $H_{B_X}\coloneqq H_{B_X^h}+H_{B_X^c}$.
The engine works as follows.
First, $X$ absorbs energy $\omega_h$ from the hot bath through the transition $\ket0\to\ket2$.
Next, through the transition $\ket2\to\ket1$, $X$ transfers the energy difference $\omega_Y=\omega_h-\omega_c$ to $Y$ as work.
Finally, $X$ returns to $\ket0$ by releasing energy $\omega_c$ into the cold bath.
The same resonant mechanism underlies the three-level maser, a paradigmatic quantum heat engine~\cite{Scovil.1959.PRL,Strasberg.2016.NJP}, as well as autonomous quantum absorption refrigerators and engines \cite{Mitchison.2019.CP,Linden.2010.PRL,Levy.2012.PRL,Kosloff.2014.ARPC}.

We consider a steady cycle in which $Y$ and the baths are refreshed at the beginning of each cycle.
The baths $B_X^h$, $B_X^c$, and $B_Y$ are initially in the canonical states at temperatures $T_h$, $T_c$, and $T_Y$, respectively, with $T_h>T_c$, and $Y$ is in the canonical state $\pi_Y\coloneqq e^{-\beta_Y H_{Y}}/Z_{Y}$ at temperature $T_Y$, where $Z_Y\coloneqq \tr(e^{-\beta_Y H_{Y}})$.
The engine $X$ starts in the fixed point $\rho_X^{\rm st}$ of a single cycle of duration $\tau$, $\rho_X^{\rm st}=\tr_{\bar{X}}[e^{-iH\tau}(\rho_X^{\rm st}\otimes\pi_{\bar{X}})e^{iH\tau}]$, where $\pi_{\bar{X}}\coloneqq\pi_Y\otimes\pi_{B_X^h}\otimes\pi_{B_X^c}\otimes\pi_{B_Y}$.
Thus, $\rho(0)=\rho_X^{\rm st}\otimes\pi_{\bar{X}}$, and $X$ returns to its initial state at the end of the cycle, $\rho_X(\tau)=\rho_X(0)$.
The entropy change of the baths of $X$ is $\Delta S_X^{\mrm{bath}}=\beta_hQ_X^h+\beta_cQ_X^c$, where $\beta_k\coloneqq1/T_k$ and $Q_X^k$ denotes the heat flowing into $B_X^k$ ($k=h,c$).

We define the work done on $X$ as $W_X\coloneqq \tr[(\rho (\tau)-\rho (0))(H_X+V_X+H_{B_X})]$ and the energy change of $X$, including its interaction energy with the baths, as $\Delta E_X\coloneqq \tr[(\rho (\tau)-\rho (0))(H_X+V_X)]$.
These quantities satisfy the first law, $\Delta E_X=W_X-Q_X^h-Q_X^c$.
We then define the efficiency of the engine as $\eta_X\coloneqq -W_X/(-Q_X^h-\eta_C^{-1}\Delta E_X-(\beta_c \eta_C)^{-1}\Delta I_X)$, where $\eta_C\coloneqq1-T_c/T_h$ is the Carnot efficiency.
For a steady cycle in which $X$ operates as an engine ($W_X<0$), combining the subsystem second law with the first law yields the bound $\eta_X\le \eta_C$ (see the SM~\cite{Supp.PhysRev} for the proof).
For comparison, we also consider the apparent efficiency $\eta_X'\coloneqq -W_X/(-Q_X^h)$, i.e., the conventional efficiency of a heat engine, which disregards both $\Delta E_X$ and the information flow $\Delta I_X$.

Figures~\ref{fig:numerics}(b)--\ref{fig:numerics}(e) show the numerical results for a single steady cycle.
As shown in Fig.~\ref{fig:numerics}(b), heat flows out of the hot bath ($Q_X^h<0$) and into the cold bath ($Q_X^c>0$) during the cycle, while work is extracted ($W_X<0$).
Figure~\ref{fig:numerics}(c) shows that the entropy production $\sigma_X$ of $X$ becomes negative as the cycle proceeds.
However, once the information flow $\Delta I_X$, which is also negative, is taken into account, $\Sigma_X=\sigma_X-\Delta I_X$ remains nonnegative at all times, as guaranteed by the subsystem second law~\eqref{eq:main.result1}.
Figure~\ref{fig:numerics}(d) shows the heat and work per cycle as functions of the coupling strength $g\coloneqq g_h=g_c$ between $X$ and its baths.
They are nearly zero for small $g$, become finite as $g$ increases, and depend nonmonotonically on $g$.
Figure~\ref{fig:numerics}(e) shows the corresponding efficiencies.
For this model with a steady cycle, $\Delta E_X=0$ and $\eta_X'=1-\omega_c/\omega_h$ hold exactly; in particular, the interaction energy $\tr[V_X\rho(t)]$ vanishes at all times (see the SM~\cite{Supp.PhysRev} for the proofs).
Consequently, the apparent efficiency $\eta_X'$ is independent of $g$ and exceeds the Carnot efficiency $\eta_C$.
In contrast, the efficiency $\eta_X$, which accounts for the information flow, satisfies $\eta_X\le \eta_C$ for all $g$, consistent with the bound derived from the subsystem second law.
The apparent excess over the Carnot efficiency can thus be interpreted as an enhancement of the efficiency by the information flow: the engine $X$ exploits the information acquired by $Y$.

\sectionprl{Conclusion}We have established a finite-time second law for each subsystem of a generic bipartite open quantum system that interacts with its baths at arbitrary coupling strengths.
By decomposing the total entropy production into nonnegative contributions attributed to the individual subsystems, we have shown that the entropy production of each subsystem is bounded from below by a generalized information flow, which incorporates correlations between the subsystems and the baths as well as between the baths themselves.
This second law reproduces the subsystem second laws for bipartite GKSL master equations and classical Markov jump processes in the Markovian limit and extends to $M$-partite systems.
Our example of an autonomous quantum heat engine coupled to single-qubit baths shows that the subsystem second law remains valid even when the entropy production of the engine is negative and its apparent efficiency exceeds the Carnot efficiency.
These findings provide a thermodynamic framework for autonomous information engines beyond the Markovian regime, including strong coupling and finite-size baths, and can help guide the design of engines that combine autonomous information processing with quantum effects rooted in system--bath correlations.
An intriguing direction is to establish thermodynamic trade-offs
between information flow, dissipation, and precision
at arbitrary coupling, extending recent results for Markovian
systems~\cite{Tanogami.2023.PRR,
Honma.2026.PRA,PhysRevL.137.160406,Tojo.2026.arxiv,
Oki.2026.arxiv} to non-Markovian dynamics~\cite{Funo2026}.

\begin{acknowledgments}
\sectionprl{Acknowledgments} 
This work was supported by JSPS KAKENHI Grants No.~JP23K13032, No.~JP26K00019, No.~JP26K00022, and No.~JP26H02015.
\end{acknowledgments}

\sectionprl{Data availability}The data are not publicly available upon publication. The data are available from the authors upon reasonable request.

\onecolumngrid
\begin{center}
    \textbf{End Matter}
\end{center}
\twocolumngrid

\sectionprl{Appendix A: Derivation of the main result \eqref{eq:main.result1}}The chain rule for the quantum relative entropy,
\begin{align}\label{eq:EM.chain}
  &D(\rho_{ABC}\|\rho_A\otimes \sigma_B\otimes \sigma_C)\notag\\
  &\quad =D(\rho_{AB}\|\rho_A\otimes\sigma_B)+D(\rho_{ABC}\|\rho_{AB}\otimes\sigma_C),
\end{align}
holds for arbitrary states $\sigma_B$ and $\sigma_C$, as can be verified directly from the definition.
In this Appendix, we denote all systems other than $A$ by $\bar{A}$ and omit the final time $\tau$ for notational simplicity.
Applying Eq.~\eqref{eq:EM.chain} to $\Sigma_{\mrm{tot}}$ yields two decompositions, depending on the order in which the baths are added:
\begin{align}\label{eq:EM.two}
  \Sigma_{\mrm{tot}}&=
  D(\rho_{\bar{B}_Y}\|\rho_{XY}\otimes \pi_{B_X})
  +D(\rho \|\rho_{\bar{B}_Y}\otimes \pi_{B_Y})\notag
  \\
  &=D(\rho_{\bar{B}_X}\|\rho_{XY}\otimes \pi_{B_Y})
  +D(\rho \|\rho_{\bar{B}_X}\otimes \pi_{B_X}).
\end{align}
Symmetrically averaging the terms that involve the same bath, we define
\begin{align}\label{eq:EM.SigmaXY}
  \Sigma_X &\coloneqq \frac12 \qty[D(\rho_{\bar{B}_Y}\|\rho_{XY}\otimes \pi_{B_X})+D(\rho \|\rho_{\bar{B}_X}\otimes \pi_{B_X})],\notag\\
  \Sigma_Y &\coloneqq \frac12 \qty[D(\rho_{\bar{B}_X}\|\rho_{XY}\otimes \pi_{B_Y})+D(\rho\|\rho_{\bar{B}_Y}\otimes \pi_{B_Y})].
\end{align}
Equation~\eqref{eq:EM.two} then implies $\Sigma_{\mrm{tot}}=\Sigma_X+\Sigma_Y$ [Eq.~\eqref{eq:additivity}], and the nonnegativity of the quantum relative entropy ensures $\Sigma_X,\Sigma_Y\ge0$.
Moreover, it follows from the definitions that the two relative entropies in $\Sigma_X$ differ by the conditional mutual information between the baths,
\begin{align}\label{eq:EM.diff}
  &I_\tau(B_X:B_Y|XY)=\notag\\
  &\quad D(\rho\|\rho_{\bar{B}_X}\otimes \pi_{B_X})-D(\rho_{\bar{B}_Y}\|\rho_{XY}\otimes \pi_{B_X}),
\end{align}
so that
\begin{align}\label{eq:EM.SigmaX.tilde}
  \Sigma_X&=\tilde{\Sigma}_X+\frac12 I_\tau(B_X:B_Y|XY),\\
  \tilde{\Sigma}_X&\coloneqq D(\rho_{XYB_X}\|\rho_{XY}\otimes \pi_{B_X}),
\end{align}
which yields Eq.~\eqref{eq:SigmaX.decomp}.
Furthermore, using Eq.~\eqref{eq:EM.chain} and the chain rule for the mutual information, we can rewrite $\tilde{\Sigma}_X$ as
\begin{align}\label{eq:EM.SigmaX.tilde2}
  \tilde{\Sigma}_X
  &=D(\rho_{\bar{B}_Y}\|\rho_{X}\otimes\rho_Y\otimes \pi_{B_X})
  -D(\rho_{XY}\|\rho_{X}\otimes\rho_Y)\notag
  \\
  &=D(\rho_{XB_X}\|\rho_{X}\otimes \pi_{B_X})
  +I_\tau(XB_X:Y)-I_\tau(X:Y)\notag
  \\
  &=D(\rho_{XB_X}\|\rho_{X}\otimes \pi_{B_X})
  +I_\tau(B_X:Y|X).
\end{align}
Finally, since the initial state~\eqref{eq:main.setup.init} gives $\rho_{XB_X}(0)=\rho_X(0)\otimes\pi_{B_X}$, i.e., $S_0(XB_X)=S_0(X)+S_0(B_X)$, we have
\begin{align}\label{eq:EM.local}
  &D(\rho_{XB_X}(\tau)\|\rho_{X}(\tau)\otimes \pi_{B_X})\notag\\
  &\quad=\Delta S(X)+\Delta S_X^{\mrm{bath}}-\Delta S(XB_X).
\end{align}
Combining Eqs.~\eqref{eq:EM.SigmaX.tilde}--\eqref{eq:EM.local} with the definition~\eqref{eq:IF.def} shows that $\Sigma_X$ in Eq.~\eqref{eq:EM.SigmaXY} coincides with that in Eq.~\eqref{eq:main.result1}, which proves the main result.
The same argument applies to $\Sigma_Y$.
Note that $\tilde{\Sigma}_X$ and $\tilde{\Sigma}_Y$ are themselves nonnegative; however, Eq.~\eqref{eq:EM.SigmaX.tilde} implies $\Sigma_{\mrm{tot}}=\tilde{\Sigma}_X+\tilde{\Sigma}_Y+I_\tau(B_X:B_Y|XY)$, i.e., their sum falls short of the total entropy production by the correlation between the baths.
In our main result, this contribution is divided equally between $X$ and $Y$.
The sum rule for the information flows in Eq.~\eqref{eq:additivity} follows from $\Sigma_{\mrm{tot}}=\Sigma_X+\Sigma_Y$ and Eq.~\eqref{eq:main.setup.totSL}:
\begin{align}\label{eq:EM.IF.sum}
  \Delta I_X+\Delta I_Y&=\sigma_X+\sigma_Y-\Sigma_{\mrm{tot}}\notag\\
  &=\Delta S(X)+\Delta S(Y)-\Delta S(XY)=\Delta I(X:Y).
\end{align}
Here, we have used only the initial state~\eqref{eq:main.setup.init} and the conservation of the total entropy, as in the derivation of Eq.~\eqref{eq:main.setup.totSL}.

\sectionprl{Appendix B: Reduction to the GKSL information flow}To analyze the Markovian limit, we consider, as in the main text, a collision model in which, at each collision, $XY$ interacts for a time $h$ with fresh bath units $B_X$ and $B_Y$ prepared in $\pi_{B_X}\otimes\pi_{B_Y}$.
Using the definition of the conditional mutual information and the absence of initial correlations between $X$ and $B_X$, we first obtain
\begin{align}
  &\Delta S(X B_X)-I_h(B_X:Y|X)\notag\\
  &=\Delta S(X)-S_h (XY)+S_h (XYB_X)-S_0(B_X).\label{eq:EM.B.decomp}
\end{align}

To evaluate $S_h(XY)$, note that the reduced state of $XY$ evolves as
\begin{align}\label{eq:EM.B.rhoXY}
  \rho_{XY}(h)&=\rho_{XY}(0)-ih[H_S,\rho_{XY}(0)]\notag\\
  &\quad+h(\mca{D}_X+\mca{D}_Y)\rho_{XY}(0)+O(h^{3/2}),
\end{align}
where $H_S\coloneqq H_X+H_Y+H_{XY}$, $\mca{D}_\nu \rho_{XY}\coloneqq\tr_{B_\nu}\{\mca{K}[V_\nu](\rho_{XY}\otimes\pi_{B_\nu})\}=\sum_{k,k'}\mca{D}[L_{kk'}^\nu]\rho_{XY}$ ($\nu=X,Y$), and $\mca{K}[V]\rho\coloneqq V\rho V-\{V^2,\rho\}/2$.
Here and in what follows, $\rho_{XY}$ without a time argument denotes $\rho_{XY}(0)$.
The term of order $\sqrt{h}$ vanishes owing to the centering condition $\tr_{B_\nu}(V_\nu\pi_{B_\nu})=0$.
Expanding the von Neumann entropy in $h$ and noting that the commutator term does not contribute at this order, we obtain
\begin{align}\label{eq:EM.B.SXY}
  S_h (XY)
  &=S_0 (XY)-h \tr(\mca{D}_X\rho_{XY}\ln \rho_{XY})\notag\\
  &\quad-h\tr(\mca{D}_Y\rho_{XY}\ln \rho_{XY})+O(h^{3/2}).
\end{align}

We next evaluate $S_h (XYB_X)$.
To this end, we introduce the Strang splitting
\begin{align}\label{eq:EM.B.Strang}
  U^{\mrm{Str}}\coloneqq e^{-iH_0 h/2}e^{-i\sqrt{h}(V_{X}+V_{Y})}e^{-iH_0 h/2},
\end{align}
which satisfies $U=U^{\mrm{Str}}+O(h^{3/2})$.
Replacing $U$ with $U^{\mrm{Str}}$ and using the unitary invariance of the von Neumann entropy, we obtain
\begin{align}
  S_h (XYB_X)&=S(\tr_{B_Y}[\rho (h)])\notag\\
  &=S(\tr_{B_Y}[\rho^{\mrm{Str}}])+O(h^{3/2})\notag\\
  &=S(\tr_{B_Y}[\Omega^{h}])+O(h^{3/2}),\label{eq:EM.B.SXYBX.Omega}
\end{align}
where $S(\rho)\coloneqq -\tr(\rho\ln\rho)$, and
\begin{align}
  \rho^{\mrm{Str}}&\coloneqq U^{\mrm{Str}}\rho (0) (U^{\mrm{Str}})^\dagger,\label{eq:EM.B.rhoStr}\\
  \Omega^{h}&\coloneqq \exp(iH_0 h/2) \rho^{\mrm{Str}} \exp(-iH_0 h/2).\label{eq:EM.B.Omega}
\end{align}
Furthermore, one can show that (see the SM~\cite{Supp.PhysRev} for the proof)
\begin{align}\label{eq:EM.B.factorization}
  &U_X\tr_{B_Y}[\Omega^{h}] U_X^\dagger\notag\\
  &=\tr_{B_Y}\qty[e^{-i\sqrt{h}V_{Y}}(\rho_{XY}^{(h/2)}\otimes \pi_{B_Y})e^{i\sqrt{h}V_{Y}}]\otimes \pi_{B_X}
  +O(h^{3/2}),
\end{align}
where $\rho_{XY}^{(h/2)}\coloneqq \tr_{B_XB_Y}[\exp(-iH_0 h/2)\rho (0)\exp(iH_0 h/2)]$ is the reduced state of $XY$ after evolution under $H_0$ for a time $h/2$, and $U_X\coloneqq \exp(i\sqrt{h}V_{X})$ is unitary.
Equation~\eqref{eq:EM.B.factorization}, and hence all results of this Appendix, also hold when $V_X$ ($V_Y$) acts on $XYB_X$ ($XYB_Y$), as shown in the SM~\cite{Supp.PhysRev}.
Expanding the first term on the right-hand side of Eq.~\eqref{eq:EM.B.factorization} in $h$ yields
\begin{align}\label{eq:EM.B.expansion}
  &\tr_{B_Y}\qty[e^{-i\sqrt{h}V_{Y}}(\rho_{XY}^{(h/2)}\otimes \pi_{B_Y})e^{i\sqrt{h}V_{Y}}]\notag\\
  &=\rho_{XY}-\frac{ih}{2} [H_S,\rho_{XY}]+h \mca{D}_Y \rho_{XY}+O(h^{3/2}).
\end{align}
Using Eqs.~\eqref{eq:EM.B.factorization} and \eqref{eq:EM.B.expansion} and the unitary invariance of the von Neumann entropy once again, we obtain
\begin{align}\label{eq:EM.B.SXYBX}
  &S_h (XYB_X)\notag\\
  &=S\qty(U_X\tr_{B_Y}[\Omega^{h}] U_X^\dagger)+O(h^{3/2})\notag\\
  &=S_0 (XY)+S_0(B_X)-h \tr(\mca{D}_Y\rho_{XY}\ln \rho_{XY})+O(h^{3/2}).
\end{align}
Substituting Eqs.~\eqref{eq:EM.B.SXY} and \eqref{eq:EM.B.SXYBX} into Eq.~\eqref{eq:EM.B.decomp}, we arrive at
\begin{align}\label{eq:EM.B.IF}
  &\Delta S(X B_X)-I_h(B_X:Y|X)\notag\\
  &\quad=\Delta S(X)+h \tr(\mca{D}_X\rho_{XY}\ln \rho_{XY})+O(h^{3/2}),
\end{align}
which coincides, to leading order in $h$, with the information flow $\dot{I}_X h$ of the bipartite GKSL master equation~\eqref{eq:GKSL.evol}.

We next evaluate $I_h(B_X:B_Y|XY)$.
Since the initial state has no correlations among $B_X$, $B_Y$, and $XY$, we have $I_0(B_X:B_Y|XY)=0$.
Moreover, $\Delta S(XYB_XB_Y)=0$ because the entire system evolves unitarily.
Hence,
\begin{align}\label{eq:EM.B.CMI}
  &I_h(B_X:B_Y|XY)=\Delta I(B_X:B_Y|XY)\notag\\
  &\quad=\Delta S(XYB_X)+\Delta S (XYB_Y)-\Delta S(XY).
\end{align}
A calculation analogous to that for $S_h(XYB_X)$ gives
\begin{align}\label{eq:EM.B.dSXYBY}
  \Delta S(XYB_Y)&=-h \tr(\mca{D}_X\rho_{XY}\ln \rho_{XY})+O(h^{3/2}).
\end{align}
Combining Eqs.~\eqref{eq:EM.B.SXY}, \eqref{eq:EM.B.SXYBX}, and \eqref{eq:EM.B.dSXYBY} with Eq.~\eqref{eq:EM.B.CMI}, we find that the terms of order $h$ cancel, so that $I_h(B_X:B_Y|XY)=O(h^{3/2})$.
Hence, the rate $I_h(B_X:B_Y|XY)/h$ vanishes as $h\to 0$, and the main result~\eqref{eq:main.result1} reduces to the subsystem second law for bipartite GKSL master equations in the Markovian limit.

\end{document}

\title{Supplemental Material for \\``Thermodynamics of Quantum Information Flows at Arbitrary Coupling''}

\author{Ryotaro Honma}
\email{ryotaro.honma@yukawa.kyoto-u.ac.jp}
\affiliation{Center for Gravitational Physics and Quantum Information, Yukawa Institute for Theoretical Physics, Kyoto University, Kitashirakawa Oiwakecho, Sakyo-ku, Kyoto 606-8502, Japan}

\author{Tan Van Vu}
\email{tan.vu@yukawa.kyoto-u.ac.jp}
\affiliation{Center for Gravitational Physics and Quantum Information, Yukawa Institute for Theoretical Physics, Kyoto University, Kitashirakawa Oiwakecho, Sakyo-ku, Kyoto 606-8502, Japan}

\begin{abstract}
This Supplemental Material provides detailed analytical calculations, including the derivation of the subsystem second law for $M$-partite systems, the Markovian (GKSL) limit, the definitions of work and efficiency, and the properties of the heat engine model used in the main text.
Equation numbers are prefixed with S [e.g., Eq.~(S1)]. 
Numbers without this prefix [e.g., Eq.~(1)] refer to the equation numbers in the main text.
\end{abstract}

\pacs{}
\maketitle

\tableofcontents

\section{Detailed derivation of the main results}\label{sec:S.Mpart}
We consider $M$ subsystems $X_1,\dots,X_M$ that are in contact with baths $B_1,\dots,B_M$, respectively, with the Hamiltonian
$H(t)=\sum_{n=1}^M H_{X_n}(t) +H_{X_1\dots X_M}(t)+\sum_{n=1}^M V_{n}(t)+\sum_{n=1}^M H_{B_n}$, where $V_n$ is the interaction between $B_n$ and the subsystems, which may involve any of $X_1,\dots,X_M$.
As in the main text, we denote $\mathcal{X}\coloneqq X_1\dots X_M$; the initial state is $\rho(0)=\rho_{\mathcal{X}}(0)\otimes\pi_{B_1}\otimes\dots\otimes\pi_{B_M}$ [cf.\ Eq.~(\MainInit)], and the entire system evolves unitarily for a time $\tau$.
The total entropy production is given by
\begin{align}\label{eq:S.Mpart.Sigmatot}
  \Sigma_{\mrm{tot}}&=D(\rho_{\mathcal{X}B_1\dots B_M}(\tau)\|\rho_{\mathcal{X}}(\tau)\otimes\pi_{B_1}\otimes\dots \otimes \pi_{B_M})\notag\\
  &=\Delta S(\mathcal{X})+\sum_{n=1}^M \Delta S_n^{\rm bath}.
\end{align}
Proposition~\ref{prop:Mmutual}, i.e., $I(A_1:\dots :A_M|B)
    =D(\rho_{A_1\dots A_MB}\| \sigma_{A_1}\otimes \dots  \otimes \sigma_{A_M}\otimes \rho_B)
    -\sum_{n=1}^M D(\rho_{A_nB}\|\sigma_{A_n}\otimes \rho_B)$, applied with $B\to \mathcal{X}$, $A_n\to B_n$, and $\sigma_{A_n}\to\pi_{B_n}$, yields
\begin{align}\label{eq:S.Mpart.decomp}
  &D(\rho_{\mathcal{X}B_1\dots B_M}(\tau)\|\rho_{\mathcal{X}}(\tau)\otimes\pi_{B_1}\otimes\dots \otimes \pi_{B_M})\notag\\
  ={}&\sum_{n=1}^M D(\rho_{\mathcal{X} B_n}(\tau)\|\rho_{\mathcal{X}}(\tau)\otimes \pi_{B_n})+I_\tau (B_1:\dots :B_M|\mathcal{X}).
\end{align}
Furthermore, using Eq.~\eqref{eq:S.prop.mutual1} of Proposition~\ref{prop:mutual} with $A\to X_n$, $B\to B_n$, and $C\to X_{\setminus n}$, we can decompose each term as
\begin{align}\label{eq:S.Mpart.cond}
  D(\rho_{\mathcal{X} B_n}(\tau)\|\rho_{\mathcal{X}}(\tau)\otimes \pi_{B_n})
  =D(\rho_{X_n B_n}(\tau)\|\rho_{X_n}(\tau)\otimes \pi_{B_n})+I_\tau (B_n:X_{\setminus n}|X_n),
\end{align}
where $X_{\setminus n}$ denotes the subsystems other than $X_n$.
Note that $I_\tau(B_1:\dots :B_M|\mathcal{X})$ is nonnegative (Proposition~\ref{prop:Mmutual.nonneg}).
Since the subsystems and the baths are initially uncorrelated, $\rho_{X_nB_n}(0)=\rho_{X_n}(0)\otimes \pi_{B_n}$, and hence $S_0(X_nB_n)=S_0(X_n)+S_0(B_n)$.
This leads to
\begin{align}\label{eq:S.Mpart.local}
  &D(\rho_{X_n B_n}(\tau)\|\rho_{X_n}(\tau)\otimes \pi_{B_n})=\Delta S(X_n)+\Delta S_{n}^{\mrm{bath}}-\Delta S(X_nB_n),
\end{align}
which is the $M$-partite counterpart of Eq.~(\MainLocal).

Thus, we obtain a nonnegative decomposition of the total entropy production:
\begin{align}
  \Sigma_{\mrm{tot}}&=\sum_{n=1}^M \Sigma_n,\label{eq:S.Mpart.sum}
  \\
  \Sigma_n&\coloneqq D(\rho_{X_n B_n}(\tau)\|\rho_{X_n}(\tau)\otimes \pi_{B_n})
  +I_\tau (B_n:X_{\setminus n}|X_n)+\frac1M I_\tau (B_1:\dots :B_M|\mathcal{X})\geq 0.\label{eq:S.Mpart.Sigmai}
\end{align}
This yields the second law $\Sigma_n\geq 0$ for each subsystem.

Furthermore, defining the information flow of subsystem $X_n$ as
\begin{align}\label{eq:S.Mpart.IF}
  \Delta I_n\coloneqq &\Delta S(X_nB_n)-
  I_\tau(B_n:X_{\setminus n}|X_n)-\frac{1}{M}I_\tau(B_1:\dots :B_M|\mathcal{X}),
\end{align}
we can rewrite $\Sigma_n$ as
\begin{align}\label{eq:S.Mpart.result}
  \Sigma_n=\Delta S(X_n)+\Delta S_n^{\mrm{bath}} -\Delta I_n\geq 0,
\end{align}
which is Eq.~(\MainResultM) in the main text.
Moreover, summing $\Sigma_n=\Delta S(X_n)+\Delta S_n^{\mrm{bath}} -\Delta I_n$ over $n$ and using Eqs.~\eqref{eq:S.Mpart.Sigmatot} and \eqref{eq:S.Mpart.sum} yields the sum rule $\sum_{n=1}^M\Delta I_n=\sum_{n=1}^M\Delta S(X_n)-\Delta S(\mathcal{X})=\Delta I(X_1:\dots:X_M)$ stated in the main text.
The decomposition for bipartite systems, Eqs.~(\MainResult), (\MainIF), (\MainAdd) and (\MainNonnega), follows immediately by setting $M=2$ [for Eq.~(\MainNonnega), combine Eqs.~\eqref{eq:S.Mpart.cond} and \eqref{eq:S.Mpart.Sigmai}].

\section{Reduction in the Markovian limit}\label{sec:S.GKSL}
In this section, we consider the Markovian limit, in which the dynamics of the subsystems is described by a GKSL master equation.
For simplicity, we first consider the bipartite case ($M=2$); the generalization to $M$ subsystems is given in Sec.~\ref{sec:S.GKSL.M}.

Collision models reproduce GKSL master equations in the Markovian, short-time limit $h\to0$, where $h$ is the collision time and the interaction strength is scaled as $1/\sqrt{h}$~\cite{Ciccarello.2022.PR}.
This corresponds to choosing the Hamiltonian such that the time evolution over each interval $h$ is given by the unitary operator [cf.\ Eqs.~(\MainGKSLU) and (\MainGKSLH)]
\begin{align}\label{eq:S.GKSL.U}
  U=\exp[-iH_0 h-i\sqrt{h}(V_{X}+V_{Y})],\\
  H_0\coloneqq H_S+H_{B_X}+H_{B_Y},\label{eq:S.GKSL.H0}\\
  H_S\coloneqq H_X+H_Y+H_{XY},\label{eq:S.GKSL.HS}
\end{align}
where $V_X$ ($V_Y$) is an interaction acting on $XYB_X$ ($XYB_Y$).
We first consider the evolution of $\rho_{XY}(t)$ over a short time interval $h$.
We write the initial state of bath $B_\nu$ ($\nu=X,Y$) as $\pi_{B_\nu}=\sum_k p_k^\nu \ket{k}\bra{k}_{B_\nu}$, where $p_k^\nu=e^{-\beta_\nu \epsilon_k^\nu}/Z_{B_\nu}$ and $H_{B_\nu}=\sum_k \epsilon_k^\nu \ket{k}\bra{k}_{B_\nu}$.
We also define the jump operators $L_{kk'}^\nu\coloneqq \sqrt{p_{k'}^\nu}\bra{k}V_\nu \ket{k'}_{B_\nu}$ acting on $XY$, which satisfy the local detailed balance condition $L_{kk'}^\nu=(L_{k'k}^\nu)^\dagger e^{-\beta_\nu (\epsilon_{k'}^\nu-\epsilon_k^\nu)/2}$.
Then, under the centering condition $\tr_{B_\nu}[V_\nu \pi_{B_\nu}]=0$, the evolution of $\rho_{XY}(t)$ over the short time interval $h$ is given by
\begin{align}
  \rho_{XY}(h)&=\rho_{XY}(0)
  -ih [H_S,\rho_{XY}(0)]
  +h \tr_{B_X}[\mca{K}[V_X]\rho_{XYB_X}(0)]+h \tr_{B_Y}[\mca{K}[V_Y]\rho_{XYB_Y}(0)]+O(h^{3/2})\notag
  \\
  &=\rho_{XY}(0)-ih[H_S,\rho_{XY}(0)]+h(\mca{D}_X+\mca{D}_Y)\rho_{XY}(0)+O(h^{3/2}),\label{eq:S.GKSL.rhoXY}
\end{align}
where $\mca{K}[V]\circ \coloneqq V\circ V-\{V^2,\circ\}/2$ and $\mca{D}_\nu\rho_{XY}\coloneqq\tr_{B_\nu}[\mca{K}[V_\nu](\rho_{XY}\otimes\pi_{B_\nu})]$.
The term of order $\sqrt{h}$ vanishes owing to the centering condition.
In terms of the jump operators, $\mca{D}_\nu$ can be rewritten as
\begin{align}\label{eq:S.GKSL.Dis}
  \tr_{B_\nu}[\mca{K}[V_\nu](\rho_{XY}\otimes\pi_{B_\nu})]
  &=\sum_k \bra{k}\mca{K}[V_\nu](\rho_{XY}\otimes\pi_{B_\nu})\ket{k}_{B_\nu}\notag\\
  &=\sum_k \bra{k}\qty(V_\nu(\rho_{XY}\otimes\pi_{B_\nu})V_\nu-\{V_\nu^2,\rho_{XY}\otimes\pi_{B_\nu}\}/2)\ket{k}_{B_\nu}\notag\\
  &=\sum_{k,k'} \bra{k}\qty(V_\nu\rho_{XY}\ket{k'}p_{k'}^\nu\bra{k'}V_\nu-\{V_\nu\ket{k'}_{B_\nu}\bra{k'}V_\nu,\rho_{XY}\otimes\pi_{B_\nu}\}/2)\ket{k}_{B_\nu}\notag\\
  &=\sum_{k,k'} L_{kk'}^\nu\rho_{XY}(L_{kk'}^\nu)^\dagger \notag\\
  &-\sum_{k,k'}\qty(\bra{k}V_\nu\ket{k'}_{B_\nu}\bra{k'}V_\nu\ket{k}_{B_\nu}p_k^\nu\rho_{XY}/2+p_k^\nu\rho_{XY}\bra{k}V_\nu\ket{k'}_{B_\nu}\bra{k'}V_\nu\ket{k}_{B_\nu}/2)\notag\\
  &=\sum_{k,k'} L_{kk'}^\nu\rho_{XY}(L_{kk'}^\nu)^\dagger -\sum_{k,k'}\{(L_{k'k}^\nu)^\dagger L_{k'k}^\nu,\rho_{XY}\}/2\notag\\
  &=\sum_{k,k'}\mca{D}[L_{kk'}^\nu]\rho_{XY},
\end{align}
where $\mca{D}[L]\circ \coloneqq L \circ L^\dagger -\{L^\dagger L, \circ\}/2$ denotes the dissipator.
Therefore, in the limit $h\to0$, Eq.~\eqref{eq:S.GKSL.rhoXY} reduces to the bipartite GKSL master equation [Eq.~(\MainGKSLME)]
\begin{align}\label{eq:S.GKSL.ME}
  \dot{\rho}_{XY}(t)=-i[H_S,\rho_{XY}(t)]+\sum_{\nu=X,Y} \sum_{k,k'}\mca{D}[L_{kk'}^\nu]\rho_{XY}(t).
\end{align}

\subsection{Information flow}\label{sec:S.GKSL.IF}
For a single collision, the information flow reads $\Delta I_X=\Delta S(XB_X)-I_h (B_X:Y|X)-I_h (B_X:B_Y|XY)/2$.
In this subsection, we evaluate the contribution $\Delta S(XB_X)-I_h (B_X:Y|X)$; the remaining contribution $I_h (B_X:B_Y|XY)$ is evaluated in Sec.~\ref{sec:S.GKSL.CMI}.
We show that this contribution reduces to the information flow of the bipartite GKSL master equation~\cite{Ptaszynski.2019.PRL.QIF},
\begin{align}
  \dot{I}_X\coloneqq\dot{S}(X)+ \sum_{k,k'}\tr_{XY}\{\mca{D}[L_{kk'}^X]\rho_{XY}(t)\ln \rho_{XY}(t)\},
\end{align}
in the sense that $\Delta S(XB_X)-I_h (B_X:Y|X)=\dot{I}_X h+O(h^{3/2})$.
Here, $\dot{S}(X)$ denotes the rate of change of $S_t(X)$ under Eq.~\eqref{eq:S.GKSL.ME}.
As in the main text, we assume that $\rho_{XY}$ has full-rank.

Using the definition of the conditional mutual information and $S_0(XB_X)=S_0(X)+S_0(B_X)$, which follows from the absence of initial correlations between $X$ and $B_X$, this contribution can be rewritten as
\begin{align}
  \Delta S(XB_X)-I_h (B_X:Y|X)
  &=-S_0(XB_X)-S_h (XY)+S_h (X)+S_h (XYB_X)\notag\\
  &=-S_0(X)-S_0(B_X)-S_h (XY)+S_h (X)+S_h (XYB_X)\notag\\
  &=\Delta S(X)-S_h (XY)+S_h (XYB_X)-S_0(B_X).\label{eq:S.IF.decomp}
\end{align}
Since $\Delta S(X)=\dot{S}(X)h+O(h^{3/2})$, it suffices to evaluate $-S_h (XY)+S_h (XYB_X)-S_0(B_X)$.
Here and in what follows, $\rho_{XY}$ without a time argument denotes $\rho_{XY}(0)$.

We first evaluate $S_h (XY)$.
Expanding the von Neumann entropy of the state in Eq.~\eqref{eq:S.GKSL.rhoXY} with respect to $h$, and noting that the commutator term does not contribute at this order, we readily obtain
\begin{align}\label{eq:S.IF.SXY}
  S_h (XY)
  &=S_0 (XY)-h \tr[(\mca{D}_X+\mca{D}_Y)\rho_{XY} \ln \rho_{XY}]+O(h^{3/2}).
\end{align}
If $\rho_{XY}$ were not of full-rank, an additional term of order $h\ln h$ could appear in Eq.~\eqref{eq:S.IF.SXY} and the following calculation would not hold.

We next evaluate $S_h (XYB_X)$.
To this end, we introduce the Strang splitting
\begin{align}\label{eq:S.IF.Strang}
  U^{\mrm{Str}}\coloneqq e^{-iH_0 h/2}e^{-i\sqrt{h}(V_{X}+V_{Y})}e^{-iH_0 h/2},
\end{align}
which approximates $U$ as $U=U^{\mrm{Str}}+O(h^{3/2})$; in fact, the error is $O(h^2)$ (Proposition~\ref{prop:Strang}).
Replacing $U$ with $U^{\mrm{Str}}$ and using the unitary invariance of the von Neumann entropy, we obtain
\begin{align}
  S_h (XYB_X)&=S(\tr_{B_Y}[\rho (h)])\notag\\
  &=S(\tr_{B_Y}[\rho^{\mrm{Str}}])+O(h^{3/2})\notag\\
  &=S(\tr_{B_Y}[\Omega^{h}])+O(h^{3/2}),\label{eq:S.IF.SXYBX.Omega}
\end{align}
where $S(\rho)\coloneqq -\tr[\rho\ln\rho]$ and
\begin{align}
  \rho^{\mrm{Str}}&\coloneqq U^{\mrm{Str}}\rho (0) (U^{\mrm{Str}})^\dagger,\label{eq:S.IF.rhoStr}\\
  \Omega^{h}&\coloneqq \exp[-i\sqrt{h}(V_{X}+V_{Y})]\exp[-iH_0 h/2]\rho(0)\exp[iH_0 h/2]\exp[i\sqrt{h}(V_{X}+V_{Y})].\label{eq:S.IF.Omega}
\end{align}
In the last line of Eq.~\eqref{eq:S.IF.SXYBX.Omega}, we used $\Omega^{h}=e^{iH_0 h/2}\rho^{\mrm{Str}}e^{-iH_0 h/2}$; since $e^{iH_0h/2}$ factorizes into a unitary on $XYB_X$ and a unitary on $B_Y$, it does not change the entropy of $\tr_{B_Y}[\,\cdot\,]$.
We also define the state after the evolution under $H_0$ for a time $h/2$,
\begin{align}\label{eq:S.IF.Omegahalf}
  \rho^{(h/2)}&\coloneqq\exp[-iH_0 h/2]\rho(0)\exp[iH_0 h/2]\notag\\
  &= \rho_{XY}^{(h/2)}\otimes \pi_{B_X}\otimes \pi_{B_Y},
\end{align}
where $\rho_{XY}^{(h/2)}\coloneqq \tr_{B_XB_Y}[\exp[-iH_0 h/2]\rho (0)\exp[iH_0 h/2]]$ is the reduced state of $XY$; the bath states remain unchanged because $[H_{B_\nu},\pi_{B_\nu}]=0$.

Next, we show that
\begin{align}\label{eq:S.IF.factorization}
  U_X\tr_{B_Y}[\Omega^{h}] U_X^\dagger
  &=\tr_{B_Y}\qty[e^{-i\sqrt{h}V_{Y}}(\rho_{XY}^{(h/2)}\otimes \pi_{B_Y})e^{i\sqrt{h}V_{Y}}]\otimes \pi_{B_X}
  +O(h^{3/2}),
\end{align}
where $U_X\coloneqq \exp[i\sqrt{h}V_{X}]$ is unitary.
Note that this relation holds even if $V_X$ ($V_Y$) acts on both $X$ and $Y$.
Using the centering condition $\tr_{B_X}[V_X\pi_{B_X}]=\tr_{B_Y}[V_Y\pi_{B_Y}]=0$, the right-hand side of Eq.~\eqref{eq:S.IF.factorization} can be expanded as
\begin{align}\label{eq:S.IF.sigma}
  \tilde{\sigma}&\coloneqq \tr_{B_Y}\qty[\exp[-i\sqrt{h}V_{Y}]\,\rho^{(h/2)}\exp[i\sqrt{h}V_{Y}]]\notag\\
  &=\rho_{XY}^{(h/2)}\otimes \pi_{B_X}-\frac{1}{2}h\tr_{B_Y}\qty[[V_Y,[V_Y,\rho^{(h/2)}]]]+O(h^{3/2}).
\end{align}
On the other hand, $\tr_{B_Y}[\Omega^{h}]$ is expanded as
\begin{align}\label{eq:S.IF.rhotilde}
  \tilde{\rho}\coloneqq \tr_{B_Y}[\Omega^{h}]&= \rho_{XY}^{(h/2)}\otimes \pi_{B_X}-i\sqrt{h}[V_X,\rho_{XY}^{(h/2)}\otimes \pi_{B_X}]\notag\\
  &\quad-\frac12 h[V_X,[V_X,\rho_{XY}^{(h/2)}\otimes \pi_{B_X}]]-\frac{1}{2}h\tr_{B_Y}\qty[[V_Y,[V_Y,\rho^{(h/2)}]]]+O(h^{3/2})\notag\\
  &\eqqcolon\tilde{\rho}^{(0)}+\sqrt{h}\tilde{\rho}^{(1)}+h\tilde{\rho}^{(2)}+O(h^{3/2}),
\end{align}
where the cross terms between $V_X$ and $V_Y$ vanish owing to the centering condition.
Thus,
\begin{align}\label{eq:S.IF.Vrho}
  U_X\tilde{\rho} U_X^\dagger
  &= \tilde{\rho}+i\sqrt{h}[V_X,\tilde{\rho}]-\frac{h}{2}[V_X,[V_X,\tilde{\rho}]]+O(h^{3/2})\notag\\
  &= \tilde{\rho}^{(0)}+\sqrt{h}\tilde{\rho}^{(1)}+h\tilde{\rho}^{(2)}
  +i\sqrt{h}[V_X,\tilde{\rho}^{(0)}+\sqrt{h}\tilde{\rho}^{(1)}]-\frac{h}{2}[V_X,[V_X,\tilde{\rho}^{(0)}]]+O(h^{3/2})\notag\\
  &=\rho_{XY}^{(h/2)}\otimes \pi_{B_X}-\frac{1}{2}h\tr_{B_Y}\qty[[V_Y,[V_Y,\rho^{(h/2)}]]]+O(h^{3/2}).
\end{align}
Comparing this with Eq.~\eqref{eq:S.IF.sigma}, we find $U_X\tilde{\rho}U_X^\dagger=\tilde{\sigma}+O(h^{3/2})$, which proves Eq.~\eqref{eq:S.IF.factorization}.

Expanding the right-hand side of Eq.~\eqref{eq:S.IF.factorization} further in $h$ yields
\begin{align}\label{eq:S.IF.expansion}
  \tr_{B_Y}\qty[e^{-i\sqrt{h}V_{Y}}(\rho_{XY}^{(h/2)}\otimes \pi_{B_Y})e^{i\sqrt{h}V_{Y}}]=\rho_{XY}(0)-\frac{ih}{2} [H_S,\rho_{XY}(0)]+h \mca{D}_Y \rho_{XY}+O(h^{3/2}).
\end{align}
Using Eqs.~\eqref{eq:S.IF.factorization} and \eqref{eq:S.IF.expansion} together with the unitary invariance of the von Neumann entropy once again, we obtain
\begin{align}\label{eq:S.IF.SXYBX}
  S_h (XYB_X)&=S\qty(\tr_{B_Y}[\Omega^{h}])+O(h^{3/2})\notag\\
  &=S\qty(U_X\tr_{B_Y}[\Omega^{h}] U_X^\dagger)+O(h^{3/2})\notag\\
  &=S(\tr_{B_Y}\qty[e^{-i\sqrt{h}V_{Y}}(\rho_{XY}^{(h/2)}\otimes \pi_{B_Y})e^{i\sqrt{h}V_{Y}}])+S_0(B_X)+O(h^{3/2})\notag\\
  &=S_0 (XY)+S_0(B_X)-h \tr[\mca{D}_Y\rho_{XY}\ln \rho_{XY}]+O(h^{3/2}).
\end{align}

Therefore, substituting Eqs.~\eqref{eq:S.IF.SXY} and \eqref{eq:S.IF.SXYBX} into Eq.~\eqref{eq:S.IF.decomp}, we arrive at
\begin{align}\label{eq:S.IF.result}
  \Delta S(X B_X)-I_h(B_X:Y|X)
  &=\Delta S(X)-\qty(S_0 (XY)-h \tr[(\mca{D}_X+\mca{D}_Y)\rho_{XY} \ln \rho_{XY}])\notag\\
  &+\qty(S_0 (XY)+S_0(B_X)-h \tr[\mca{D}_Y\rho_{XY}\ln \rho_{XY}])-S_0(B_X)+O(h^{3/2})\notag\\
  &=\Delta S(X)+h \tr[\mca{D}_X\rho_{XY}\ln \rho_{XY}]+O(h^{3/2})\notag\\
  &=\dot{I}_X h+O(h^{3/2}),
\end{align}
which shows that $\Delta S(XB_X)-I_h(B_X:Y|X)$ reduces to the information flow of the bipartite GKSL master equation.

\subsection{Vanishing of the correlation between the baths}\label{sec:S.GKSL.CMI}
Since the initial state is $\rho_{XY}(0)\otimes \pi_{B_X}\otimes \pi_{B_Y}$, we have $I_0(B_X:B_Y|XY)=0$.
Hence, $I_h(B_X:B_Y|XY)=S_h (XYB_X)+S_h (XYB_Y)-S_h (XY)-S_h (XYB_XB_Y)$ can be rewritten as
\begin{align}\label{eq:S.CMI.def}
  I_h(B_X:B_Y|XY)&=\Delta I(B_X:B_Y|XY)\notag\\
  &=\Delta S(XYB_X)+\Delta S (XYB_Y)-\Delta S(XY)-\Delta S (XYB_XB_Y)\notag\\
  &=\Delta S(XYB_X)+\Delta S (XYB_Y)-\Delta S(XY),
\end{align}
where we used $\Delta S(XYB_XB_Y)=0$, which follows from the unitary evolution of the entire system.
From Eqs.~\eqref{eq:S.IF.SXY} and \eqref{eq:S.IF.SXYBX}, we already have
\begin{align}\label{eq:S.CMI.SXY}
  S_h (XY)
  &=S_0 (XY)-h \tr[\mca{D}_X\rho_{XY}\ln \rho_{XY}] -h\tr[\mca{D}_Y\rho_{XY}\ln \rho_{XY}]+O(h^{3/2}),
  \\
  \therefore \;\Delta S(XY) &=-h \tr[\mca{D}_X\rho_{XY}\ln \rho_{XY}] -h\tr[\mca{D}_Y\rho_{XY}\ln \rho_{XY}]+O(h^{3/2}),
\end{align}
and
\begin{align}\label{eq:S.CMI.SXYBX}
  S_h (XYB_X)
  &=S_0 (XY)+S_0(B_X)-h \tr[\mca{D}_Y\rho_{XY}\ln \rho_{XY}]+O(h^{3/2}),
  \\
  \therefore \;\Delta S(XYB_X) &=-h \tr[\mca{D}_Y\rho_{XY}\ln \rho_{XY}]+O(h^{3/2}).
\end{align}
A calculation analogous to that for $S_h(XYB_X)$ gives
\begin{align}\label{eq:S.CMI.SXYBY}
  S_h (XYB_Y)
  &=S_0 (XY)+S_0(B_Y)-h \tr[\mca{D}_X\rho_{XY}\ln \rho_{XY}]+O(h^{3/2}),
  \\
  \therefore \;\Delta S(XYB_Y)&=-h \tr[\mca{D}_X\rho_{XY}\ln \rho_{XY}]+O(h^{3/2}).
\end{align}
Therefore, the terms of order $h$ cancel, and
\begin{align}\label{eq:S.CMI.result}
  I_h(B_X:B_Y|XY)
  &=\Delta S(XYB_X)+\Delta S (XYB_Y)-\Delta S(XY)\notag\\
  &=O(h^{3/2}).
\end{align}
Its rate $I_h(B_X:B_Y|XY)/h$ thus vanishes in the limit $h\to0$.

\subsection{Entropy change of the baths}\label{sec:S.GKSL.bath}
In Secs.~\ref{sec:S.GKSL.IF} and \ref{sec:S.GKSL.CMI}, we have confirmed that the information flow reduces to that of the bipartite GKSL master equation.
Here, we show that the entropy change of the baths also reduces to that in the GKSL description.
Without loss of generality, we consider subsystem $X$.

For a single collision, the state of the entire system evolves as
\begin{align}\label{eq:S.bath.rho}
  \rho(h)&=U\rho(0)U^\dagger\notag\\
  &=\rho(0)-i\sqrt{h}[V_X+V_Y,\rho(0)]
  -ih[H_0,\rho(0)]\notag\\
  &+h \mca{K}[V_X+V_Y]\rho(0)+O(h^{3/2}),
\end{align}
from which we obtain
\begin{align}\label{eq:S.bath.rhoBX}
  \rho_{B_X}(h)&=\pi_{B_X}-i\sqrt{h}\tr_{XY}\qty[[V_X,\rho_{XY}\otimes\pi_{B_X}]]+h \tr_{XY}[\mca{K}[V_X](\rho_{XY}\otimes\pi_{B_X})]+O(h^{3/2}),
\end{align}
where we used the centering condition $\tr_{B_Y}[V_Y\pi_{B_Y}]=0$ and $[H_{B_X},\pi_{B_X}]=0$.
Hence, the entropy change of the bath is
\begin{align}\label{eq:S.bath.dS}
  \Delta S_X^{\mrm{bath}}&=\beta_X\tr_{B_X}[(\rho_{B_X}(h)-\pi_{B_X})H_{B_X}]\notag\\
  &=\beta_X\tr_{B_X}\qty[\qty(-i\sqrt{h}\tr_{XY}\qty[[V_X,\rho_{XY}\otimes\pi_{B_X}]]+h \tr_{XY}[\mca{K}[V_X](\rho_{XY}\otimes\pi_{B_X})])H_{B_X}]+O(h^{3/2})\notag\\
  &=h\beta_X\tr_{B_X}\qty[\tr_{XY}[\mca{K}[V_X](\rho_{XY}\otimes\pi_{B_X})]H_{B_X}]+O(h^{3/2}),
\end{align}
where the term of order $\sqrt{h}$ vanishes because $\tr([V_X,\rho_{XY}\otimes\pi_{B_X}]H_{B_X})=\tr(V_X[\rho_{XY}\otimes\pi_{B_X},H_{B_X}])=0$.
Using $\pi_{B_X}=\sum_k p_k^X \ket{k}\bra{k}$ and $H_{B_X}=\sum_k \epsilon_k^X \ket{k}\bra{k}$, where we omit the subscript $B_X$ of $\ket{k}_{B_X}$ for notational simplicity, we obtain
\begin{align}\label{eq:S.bath.calc}
  &\tr_{B_X}\qty[\tr_{XY}[\mca{K}[V_X](\rho_{XY}\otimes\pi_{B_X})]H_{B_X}]\notag\\
  &=\sum_k \bra{k}\tr_{XY}[\mca{K}[V_X](\rho_{XY}\otimes\pi_{B_X})]H_{B_X}\ket{k}\notag\\
  &=\sum_k \epsilon_k^X \bra{k}\tr_{XY}\qty[V_X(\rho_{XY}\otimes\pi_{B_X})V_X-V_X^2(\rho_{XY}\otimes\pi_{B_X})/2-(\rho_{XY}\otimes\pi_{B_X})V_X^2/2]\ket{k}\notag\\
  &=\sum_k \epsilon_k^X \tr_{XY}\Bigl[\sum_{k'}p_{k'}^X\bra{k}V_X\ket{k'}\rho_{XY}\bra{k'}V_X\ket{k}\notag\\
  &-\sum_{k'}p_k^X\bra{k}V_X\ket{k'}\bra{k'}V_X\ket{k}\rho_{XY}/2-\sum_{k'}p_k^X\rho_{XY}\bra{k}V_X\ket{k'}\bra{k'}V_X\ket{k}/2\Bigr]\notag\\
  &=\sum_{k,k'} \epsilon_k^X \tr_{XY}[L_{kk'}^X\rho_{XY}(L_{kk'}^X)^\dagger]
  -\sum_{k,k'} \epsilon_k^X \tr_{XY}[\{(L_{k'k}^X)^\dagger L_{k'k}^X,\rho_{XY}\}/2]\notag\\
  &=\sum_{k,k'} \epsilon_k^X \tr_{XY}[L_{kk'}^X\rho_{XY}(L_{kk'}^X)^\dagger]
  -\sum_{k,k'} \epsilon_{k'}^X \tr_{XY}[\{(L_{kk'}^X)^\dagger L_{kk'}^X,\rho_{XY}\}/2]\notag\\
  &=\sum_{k,k'} (\epsilon_k^X-\epsilon_{k'}^X) \tr_{XY}[L_{kk'}^X\rho_{XY}(L_{kk'}^X)^\dagger].
\end{align}

On the other hand, in the GKSL description, the rate of entropy change of the bath, defined through the local detailed balance condition, reads
\begin{align}\label{eq:S.bath.GKSL}
  \dot{S}_X^{\mrm{bath}}=-\sum_{k,k'}\beta_X(\epsilon_{k'}^X-\epsilon_{k}^X)\tr[L_{kk'}^X\rho_{XY}(L_{kk'}^X)^\dagger].
\end{align}
Comparing Eqs.~\eqref{eq:S.bath.dS}--\eqref{eq:S.bath.GKSL}, we find $\Delta S_X^{\mrm{bath}}=\dot{S}_X^{\mrm{bath}}h+O(h^{3/2})$; that is, the entropy change of the bath defined from its energy change coincides with that in the GKSL description.

\subsection{Generalization to $M$ subsystems}\label{sec:S.GKSL.M}
The above calculation extends directly to the $M$-partite setup of Sec.~\ref{sec:S.Mpart}, in which $V_n$ acts on $\mathcal{X}B_n$ and satisfies $\tr_{B_n}[V_n\pi_{B_n}]=0$.
The unitary operator for a single collision is
\begin{align}
  U=\exp\Bigl[-iH_0 h-i\sqrt{h}\sum_{n=1}^M V_n\Bigr],\qquad
  H_0\coloneqq H_{\mathcal{X}}+\sum_{n=1}^M H_{B_n},\qquad
  H_{\mathcal{X}}\coloneqq\sum_{n=1}^M H_{X_n}+H_{X_1\dots X_M}.
\end{align}
Since the cross terms between different $V_m$ vanish owing to the centering condition, the same calculation as in Eqs.~\eqref{eq:S.GKSL.rhoXY} and \eqref{eq:S.GKSL.Dis} yields
\begin{align*}
  \rho_{\mathcal{X}}(h)&=\rho_{\mathcal{X}}-ih[H_{\mathcal{X}},\rho_{\mathcal{X}}]+h\sum_{m=1}^M\mca{D}_m\rho_{\mathcal{X}}+O(h^{3/2}),\\
  \mca{D}_m\rho_{\mathcal{X}}&\coloneqq\tr_{B_m}[\mca{K}[V_m](\rho_{\mathcal{X}}\otimes\pi_{B_m})]=\sum_{k,k'}\mca{D}[L_{kk'}^m]\rho_{\mathcal{X}},
\end{align*}
where $\rho_{\mathcal{X}}$ without a time argument denotes $\rho_{\mathcal{X}}(0)$, and $p_k^m$, $\epsilon_k^m$, and $L_{kk'}^m$ are defined as in Sec.~\ref{sec:S.GKSL} with $\nu$ replaced by $m$.
In the limit $h\to0$, we thus obtain the $M$-partite GKSL master equation $\dot\rho_{\mathcal{X}}=-i[H_{\mathcal{X}},\rho_{\mathcal{X}}]+\sum_{m}\mca{D}_m\rho_{\mathcal{X}}$, for which the information flow of $X_n$ is defined as~\cite{Ptaszynski.2019.PRL.QIF}
\begin{align}
  \dot{I}_n \coloneqq \dot{S}(X_n)+\tr[\mca{D}_n\rho_{\mathcal{X}}\ln\rho_{\mathcal{X}}].
\end{align}
We first show that $\Delta S(X_nB_n)-I_h(B_n:X_{\setminus n}|X_n)=\dot{I}_n h+O(h^{3/2})$.
Expanding the von Neumann entropy of $\rho_{\mathcal{X}}(h)$ as in Eq.~\eqref{eq:S.IF.SXY}, we obtain
\begin{align}
  S_h(\mathcal{X})&=S_0(\mathcal{X})-h\sum_{m=1}^M\tr[\mca{D}_m\rho_{\mathcal{X}}\ln\rho_{\mathcal{X}}]+O(h^{3/2}),\label{eq:S.IF.Markov.SX}
\end{align}
where $\rho_{\mathcal{X}}$ is assumed to have full-rank.
Replacing $V_X$, $V_Y$, $\pi_{B_X}$, and $\pi_{B_Y}$ in Sec.~\ref{sec:S.GKSL.IF} with $V_n$, $\sum_{m(\neq n)}V_m$, $\pi_{B_n}$, and $\pi_{B_{\setminus n}}\coloneqq \bigotimes_{m(\neq n)}\pi_{B_m}$, respectively, and noting that the dissipator generated by $\sum_{m(\neq n)}V_m$ is $\sum_{m(\neq n)}\mca{D}_m$ because the cross terms vanish (Proposition~\ref{prop:Strang} holds with $V_X+V_Y$ replaced by $\sum_{m}V_m$), we obtain
\begin{align}
  S_h(\mathcal{X}B_n)&=S_0(\mathcal{X}B_n) -h\sum_{m(\neq n)}\tr[\mca{D}_m\rho_{\mathcal{X}}\ln\rho_{\mathcal{X}}]+O(h^{3/2}).\label{eq:S.IF.Markov.SXBn}
\end{align}
Substituting these results into the decomposition analogous to Eq.~\eqref{eq:S.IF.decomp}, we obtain
\begin{align}
  \Delta S(X_nB_n)-I_h(B_n:X_{\setminus n}|X_n)
  &=\Delta S(X_n)-S_h(\mathcal{X})+S_h(\mathcal{X}B_n)-S_0(B_n)\notag\\
  &=\Delta S(X_n)+h\tr[\mca{D}_n\rho_{\mathcal{X}}\ln\rho_{\mathcal{X}}]+O(h^{3/2}),\label{eq:S.IF.Markov1}
\end{align}
which equals $\dot{I}_n h+O(h^{3/2})$ because $\Delta S(X_n)=\dot{S}(X_n)h+O(h^{3/2})$.

Next, we show that the correlation among the baths is negligible. 
Since $I_0(B_1:\dots:B_M|\mathcal{X})=0$ and $\Delta S(\mathcal{X}B_1\dots B_M)=0$, we obtain
\begin{align}
  I_h(B_1:\dots:B_M|\mathcal{X})&=\Delta I(B_1:\dots:B_M|\mathcal{X})\notag\\
  &=\sum_{n=1}^M[\Delta S(\mathcal{X}B_n)-\Delta S(\mathcal{X})]-[\Delta S(\mathcal{X}B_1\dots B_M)-\Delta S(\mathcal{X})]\notag\\
  &=\sum_{n=1}^M\Delta S(\mathcal{X}B_n)-(M-1)\Delta S(\mathcal{X})\notag\\
  &=-h\sum_{n=1}^M \sum_{m(\neq n)}\tr[\mca{D}_m\rho_{\mathcal{X}}\ln\rho_{\mathcal{X}}]+(M-1)h\sum_{m=1}^M\tr[\mca{D}_m\rho_{\mathcal{X}}\ln\rho_{\mathcal{X}}]+O(h^{3/2})\notag\\
  &=O(h^{3/2}),\label{eq:S.IF.Markov2}
\end{align}
where we used Eqs.~\eqref{eq:S.IF.Markov.SX} and \eqref{eq:S.IF.Markov.SXBn} in the fourth equality and $\sum_{n=1}^M\sum_{m(\neq n)}a_m=(M-1)\sum_{m=1}^M a_m$ in the last one; that is, the terms of order $h$ cancel.
Substituting Eqs.~\eqref{eq:S.IF.Markov1} and \eqref{eq:S.IF.Markov2} into Eq.~\eqref{eq:S.Mpart.IF} with $\tau=h$, we obtain $\Delta I_n=\dot{I}_n h+O(h^{3/2})$.

Finally, we calculate the entropy change of the baths.
For a single collision, the state of $B_n$ evolves as
\begin{align}\label{eq:S.bath.rhoBn}
  \rho_{B_n}(h)&=\pi_{B_n}-i\sqrt{h}\tr_{\mca{X}}\qty[[V_n,\rho_{\mca{X}}\otimes\pi_{B_n}]]+h \tr_{\mca{X}}[\mca{K}[V_n](\rho_{\mca{X}}\otimes\pi_{B_n})]+O(h^{3/2}),
\end{align}
where the contributions of $V_m$ ($m\neq n$) vanish under the partial trace over $\mathcal{X}B_{\setminus n}$ owing to the centering condition.
The same calculation as in Sec.~\ref{sec:S.GKSL.bath} yields
\begin{align}\label{eq:S.bath.multi}
  \Delta S_n^{\mrm{bath}}&=\beta_n\tr_{B_n}[(\rho_{B_n}(h)-\pi_{B_n})H_{B_n}]\notag\\
  &=h\beta_n\sum_{k,k'} (\epsilon_k^n-\epsilon_{k'}^n) \tr_{\mca{X}}[L_{kk'}^n\rho_{\mca{X}}(L_{kk'}^n)^\dagger]+O(h^{3/2}).
\end{align}
On the other hand, in the GKSL description, the rate of entropy change of the bath, defined through the local detailed balance condition, reads
\begin{align}\label{eq:S.bath.GKSL.multi}
  \dot{S}_n^{\mrm{bath}}=-\sum_{k,k'}\beta_n(\epsilon_{k'}^n-\epsilon_{k}^n)\tr[L_{kk'}^n\rho_{\mca{X}}(L_{kk'}^n)^\dagger].
\end{align}
Thus, we find $\Delta S_n^{\mrm{bath}}=\dot{S}_n^{\mrm{bath}}h+O(h^{3/2})$.

The above discussion shows that, in the Markovian limit, Eq.~(\MainResultM) of the main text reduces to the subsystem second law for $M$-partite GKSL master equations, $\dot{S}(X_n)+\dot{S}_n^{\mrm{bath}}-\dot{I}_n\geq 0$.

\section{Work and efficiency}\label{sec:S.work}
\subsection{First law}\label{sec:S.work.first}
We first consider the case in which $X$ is in contact with a single bath $B_X$ at inverse temperature $\beta_X$.
We define the work $W_X$, the heat $Q_X$, and the energy change $\Delta E_X$ of subsystem $X$ as
\begin{align}
  W_X&\coloneqq \tr[(H_X(\tau)+V_X(\tau)+H_{B_X})\rho(\tau)]-\tr[(H_X(0)+V_X(0)+H_{B_X})\rho(0)],\label{eq:S.work.W}
  \\
  Q_X&\coloneqq \tr[H_{B_X}\rho(\tau)]-\tr[H_{B_X}\rho(0)],\label{eq:S.work.Q}
  \\
  \Delta E_X&\coloneqq \tr[(H_X(\tau)+V_X(\tau))\rho(\tau)]-\tr[(H_X(0)+V_X(0))\rho(0)].\label{eq:S.work.E}
\end{align}
The heat $Q_X$ coincides with that defined in Eq.~(\MainHeat).
These quantities satisfy the first law $\Delta E_X=W_X-Q_X$.
If $V_X(0)=V_X(\tau)=0$, $\Delta E_X$ reduces to the energy change of subsystem $X$.

Eliminating $Q_X$ from the second law $\Delta S(X)+\Delta S_X^{\mrm{bath}}-\Delta I_X\geq 0$ [Eq.~(\MainResult)] by using the first law and $\Delta S_X^{\mrm{bath}}=\beta_X Q_X$, we obtain
\begin{align}\label{eq:S.work.SL1}
  \Delta S(X)+\beta_X (W_X-\Delta E_X)-\Delta I_X\geq 0.
\end{align}
Furthermore, defining the energy $E_X(t)\coloneqq\tr[(H_X(t)+V_X(t))\rho(t)]$ and the nonequilibrium free energy $F_X(t)\coloneqq E_X(t)-\beta_X^{-1}S_t(X)$ of $X$, we can rewrite the second law as
\begin{align}\label{eq:S.work.SL2}
  W_X-\Delta F_X-\beta_X^{-1} \Delta I_X\geq 0.
\end{align}

The above discussion can easily be extended to the case of multiple baths.
Denoting the heat flowing into bath $B_X^k$ and its inverse temperature by $Q_X^k$ and $\beta_X^k$, respectively, we have the second law $\Delta S(X)+\sum_{k} \beta_X^k Q_X^k-\Delta I_X\geq 0$ and the first law
\begin{align}\label{eq:S.work.first.multi}
  \Delta E_X=W_X-\sum_{k} Q_X^k.
\end{align}

\subsection{Efficiency of the heat engine}\label{sec:S.work.eff}
We first consider subsystem $X$ in contact with two baths: a hot bath $B_X^h$ at inverse temperature $\beta_h$ and a cold bath $B_X^c$ at inverse temperature $\beta_c$ (temperatures $T_h\coloneqq1/\beta_h$ and $T_c\coloneqq1/\beta_c$).
We assume that $X$ operates as a heat engine that does work on $Y$ via $H_{XY}$, i.e., $W_X\le 0$.
We consider a steady cycle with $\Delta S(X)=0$.
Such steady cycles can be realized, for example, in systems that repeatedly interact with fresh bath units, such as collision models.
Note that, in general, $\Delta E_X\neq 0$ even for a steady cycle because it includes the interaction energy between $X$ and its baths.
The second law now reads
\begin{align}\label{eq:S.eff.SL}
  \beta_h Q_X^h+\beta_c Q_X^c-\Delta I_X\geq 0.
\end{align}
Using the first law $\Delta E_X= W_X-Q_X^c-Q_X^h$, we can eliminate $Q_X^c$ and obtain
\begin{align}\label{eq:S.eff.Qc2}
  \beta_h Q_X^h+\beta_c (W_X-Q_X^h-\Delta E_X)-\Delta I_X\geq 0
  \\
  \therefore \; -W_X\le -\eta_C Q_X^h-\Delta E_X-(\beta_c)^{-1}\Delta I_X,
\end{align}
where $\eta_C\coloneqq 1-T_c/T_h=1-\beta_h/\beta_c$ is the Carnot efficiency.
From the assumption $W_X\le 0$, we see that $0\le -W_X\le -\eta_C Q_X^h-\Delta E_X-(\beta_c)^{-1}\Delta I_X$.
Therefore, the efficiency of the heat engine defined in the main text,
\begin{align}\label{eq:S.eff2.pump}
  \eta_X&\coloneqq \frac{-W_X}{-Q_X^h-\eta_C^{-1}\Delta E_X-(\beta_c \eta_C)^{-1}\Delta I_X}\le \eta_C,
\end{align}
is bounded by the Carnot efficiency; the denominator is positive whenever $W_X<0$.

\section{Properties of the heat engine model}
In this section, we prove several properties specific to the heat engine model used as a numerical example in the main text.
We first restate the Hamiltonian of the model, which is time independent:
\begin{equation}\label{eq:S.ex.H}
  \begin{gathered}
    H_X=\omega_c\dyad{1}_X+\omega_h\dyad{2}_X,\; H_Y=\frac{\omega_Y}{2}\sigma_z^Y,\\
    H_{XY}=g_{XY}\bigl(\dyad{1}{2}_X\sigma_+^Y+{\rm h.c.}\bigr),\;    V_Y=g_Y\bigl(\sigma_+^Y\sigma_-^{B_Y}+{\rm h.c.}\bigr),\\
    V_X^h=g_h\bigl(\dyad{2}{0}_X\sigma_-^{B_X^h}+{\rm h.c.}\bigr),\;
    V_X^c=g_c\bigl(\dyad{0}{1}_X\sigma_+^{B_X^c}+{\rm h.c.}\bigr),\\
    H_{B_X^h}=\frac{\omega_h}{2}\sigma_z^{B_X^h},\; H_{B_X^c}=\frac{\omega_c}{2}\sigma_z^{B_X^c},\; H_{B_Y}=\frac{\omega_Y}{2}\sigma_z^{B_Y},
  \end{gathered}
\end{equation}
where $\omega_Y=\omega_h-\omega_c$, $\sigma_{x,y,z}^\nu$ are the Pauli matrices on $\mca{H}_\nu$, and $\sigma_{\pm}^\nu\coloneqq(\sigma_{x}^\nu\pm i\sigma_{y}^\nu)/2$.
We also write $V_X\coloneqq V_X^h+V_X^c$.
The initial state is $\rho(0)=\rho_X^{\rm st} \otimes \pi_Y \otimes \pi_{B_X^h}\otimes \pi_{B_X^c}\otimes \pi_{B_Y}=:\rho_X^{\rm st}\otimes \pi_{\bar{X}}$, where $\rho_X^{\rm st}$ is the steady state of $X$ determined as the fixed point of a single cycle described in the main text.

\subsection{First property: $\Delta E_X=0$ and $\ev{V_X}_t=0$}
The first property is that $\Delta E_X=0$ holds exactly in the steady cycle.
Hereinafter, $\ev{A}_t\coloneqq \tr[A\rho (t)]$ denotes the expectation value of an observable $A$ at time $t$, and $\Delta \ev{A}\coloneqq \ev{A}_\tau-\ev{A}_0$.
By definition, $\Delta E_X=\Delta \ev{H_X}+\Delta \ev{V_X}$.
Even for a steady cycle, in which $\Delta \ev{H_X}=0$, $\Delta E_X$ is nonzero in general because the interaction energy $\ev{V_X}_t$ can change during the cycle.
In the present model, however, one can prove that $\ev{V_X}_t=0$ for all $t$, and hence $\Delta E_X=0$ in the steady cycle.

We now prove $\ev{V_X}_t=0$ for any initial state of the form $\rho(0)=\rho_X(0)\otimes\pi_{\bar X}$ with arbitrary $\rho_X(0)$.
For notational simplicity, we define $H_{\mrm{int}}\coloneqq H_{XY}+V_X+V_Y$, $H_{\mrm{loc}}\coloneqq H-H_{\mrm{int}}=H_X+H_Y+H_{B_X^h}+H_{B_X^c}+H_{B_Y}$, and $H_{\bar X}\coloneqq H_{\mrm{loc}}-H_X=H_Y+H_{B_X^h}+H_{B_X^c}+H_{B_Y}$.
Since $\omega_Y=\omega_h-\omega_c$, all the interactions satisfy $[H_{\mrm{loc}},H_{XY}]=[H_{\mrm{loc}},V_X^h]=[H_{\mrm{loc}},V_X^c]=[H_{\mrm{loc}},V_Y]=0$, and hence $[H_{\mrm{loc}},H_{\mrm{int}}]=0$.
We first prove that the coherences of $\rho_X(0)$, i.e., its off-diagonal elements in the eigenbasis of $H_X$, do not contribute to $\ev{V_X}_t$.
For an operator $A$ on $\mca{H}_X$ and $t\in \mbb{R}$ we define the map $\mca{F}_t(A)\coloneqq\tr[V_X\,e^{-iHt}(A\otimes\pi_{\bar X})e^{iHt}]$, which is linear in $A$ and satisfies $\mca{F}_t(\rho_X(0))=\ev{V_X}_t$.
Since $\pi_{\bar X}$ commutes with $H_{\bar X}$, we have $e^{-iH_{\mrm{loc}}s}(A\otimes\pi_{\bar X})e^{iH_{\mrm{loc}}s}=(e^{-iH_Xs}Ae^{iH_Xs})\otimes\pi_{\bar X}$ for any $s\in\mbb{R}$.
Using this together with $[H_{\mrm{loc}},H]=0$ and $[H_{\mrm{loc}},V_X]=0$, we obtain
\begin{align}
  \mca{F}_t(e^{-iH_Xs}Ae^{iH_Xs})
  &=\tr[V_X\,e^{-iHt}e^{-iH_Xs}(A\otimes\pi_{\bar X})e^{iH_Xs}e^{iHt}]\notag\\
  &=\tr[V_X\,e^{-iHt}e^{-iH_{\mrm{loc}}s}(A\otimes\pi_{\bar X})e^{iH_{\mrm{loc}}s}e^{iHt}]\notag\\
  &=\tr[(e^{iH_{\mrm{loc}}s}V_Xe^{-iH_{\mrm{loc}}s})\,e^{-iHt}(A\otimes\pi_{\bar X})e^{iHt}]\notag\\
  &=\mca{F}_t(A).\label{eq:S.cov}
\end{align}
Let $\{\ket a\}_{a=0}^2$ be the eigenstates of $H_X$ with energies $(\epsilon_0,\epsilon_1,\epsilon_2)=(0,\omega_c,\omega_h)$.
Setting $A=\dyad{a}{b}$ in Eq.~\eqref{eq:S.cov} and using $e^{-iH_Xs}\dyad{a}{b}\,e^{iH_Xs}=e^{-i(\epsilon_a-\epsilon_b)s}\dyad{a}{b}$, we find $[1-e^{-i(\epsilon_a-\epsilon_b)s}]\,\mca{F}_t(\dyad{a}{b})=0$ for all $s\in\mbb{R}$.
Since the energy levels of $X$ are nondegenerate, $\epsilon_a\neq\epsilon_b$ for $a\neq b$, and hence
\begin{equation}\label{eq:S.coh}
  \mca{F}_t(\dyad{a}{b})=0\qquad (a\neq b).
\end{equation}
Expanding $\rho_X(0)=\sum_{a,b}q_{ab}\dyad{a}{b}$, we conclude that
\begin{equation}\label{eq:S.pop}
  \ev{V_X}_t=\sum_a q_{aa}\,\mca{F}_t(\dyad{a}),
\end{equation}
which depends on $\rho_X(0)$ only through its populations $q_{aa}$.
Defining $\tilde{\rho}_X(0)\coloneqq \sum_a q_{aa}\dyad{a}$, we can rewrite Eq.~\eqref{eq:S.pop} as $\ev{V_X}_t=\mca{F}_t(\tilde{\rho}_X(0))$.

We then prove that the contribution of the populations of $\rho_X(0)$, i.e., of its diagonal elements, to $\ev{V_X}_t$ also vanishes.
Defining $\tilde{\rho}(0)\coloneqq \tilde{\rho}_X(0)\otimes \pi_{\bar X}$ and using $[H_{\mrm{loc}},V_X]=0$, we obtain
\begin{align}
  \ev{V_X}_t&=\tr[V_Xe^{-iHt}\tilde{\rho}(0)e^{iHt}]\notag\\
  &=\tr[V_Xe^{-iH_{\mrm{int}}t}\tilde{\rho}(0)e^{iH_{\mrm{int}}t}].\label{eq:S.VX0}
\end{align}
Next, we introduce $P\coloneqq \sigma_z^Y\sigma_z^{B_X^h}\sigma_z^{B_X^c}$, which is Hermitian and satisfies $P^2=\mbm{1}$.
Since $\sigma_z^\nu$ anticommutes with $\sigma_\pm^\nu$ and each interaction term in Eq.~\eqref{eq:S.ex.H} contains exactly one of $\sigma_\pm^Y$, $\sigma_\pm^{B_X^h}$, and $\sigma_\pm^{B_X^c}$, we have $PV_XP=-V_X$ and $PH_{\mrm{int}}P=-H_{\mrm{int}}$.
Moreover, $P\tilde{\rho}(0)P=\tilde{\rho}(0)$ holds because $\pi_{\bar X}$ commutes with $\sigma_z^Y$, $\sigma_z^{B_X^h}$, and $\sigma_z^{B_X^c}$.
Inserting $P^2=\mbm{1}$ between the operators in Eq.~\eqref{eq:S.VX0} and using these relations, we obtain
\begin{align}
  \ev{V_X}_t&=\tr[(Pe^{-iH_{\mrm{int}}t}P)(P\tilde{\rho}(0)P)(Pe^{iH_{\mrm{int}}t}P)(PV_XP)]\notag\\
  &=\tr[e^{iH_{\mrm{int}}t}\tilde{\rho}(0)e^{-iH_{\mrm{int}}t}(-V_X)]\notag\\
  &=-\ev{V_X}_{-t},\label{eq:S.VX1}
\end{align}
where $\ev{V_X}_{-t}$ denotes the expectation value of $V_X$ in the state $e^{iHt}\rho(0)e^{-iHt}$, i.e., at time $-t$; the last equality follows from Eqs.~\eqref{eq:S.pop} and \eqref{eq:S.VX0}, which hold for any $t\in\mbb{R}$.
On the other hand, let $O^\top$ denote the transpose of an operator $O$ in the product basis of the local energy eigenstates.
In this basis, $H_{\mrm{int}}$ and $V_X$ are real symmetric matrices, and $\tilde{\rho}(0)$ is diagonal because $\tilde{\rho}_X(0)$ is diagonal in the eigenbasis of $H_X$ by definition and $\pi_{\bar X}$ is a product of canonical states.
Using $\tr(O^\top)=\tr(O)$ together with $H_{\mrm{int}}^\top=H_{\mrm{int}}$, $V_X^\top=V_X$, and $\tilde{\rho}(0)^\top=\tilde{\rho}(0)$, we obtain
\begin{align}
  \ev{V_X}_t&=\tr[(e^{-iH_{\mrm{int}}t}\tilde{\rho}(0)e^{iH_{\mrm{int}}t}V_X)^\top]\notag\\
  &=\tr[V_X^\top(e^{iH_{\mrm{int}}t})^\top\tilde{\rho}(0)^\top(e^{-iH_{\mrm{int}}t})^\top]\notag\\
  &=\tr[V_X e^{iH_{\mrm{int}}t}\tilde{\rho}(0)e^{-iH_{\mrm{int}}t}]\notag\\
  &=\ev{V_X}_{-t}.\label{eq:S.VX2}
\end{align}
Combining Eqs.~\eqref{eq:S.VX1} and \eqref{eq:S.VX2}, we obtain $\ev{V_X}_t=0$.

\subsection{Second property: $W_X=-\Delta \ev{H_Y+H_{B_Y}}$}
The second property is that $W_X=-\Delta \ev{H_Y+H_{B_Y}}$; that is, all the energy released from $X$ and $B_X$ flows into $Y$ and $B_Y$.
In contrast to $\Delta E_X=0$, this relation does not rely on the steady-cycle condition and holds for any $\tau$.
Since $[H_{\mrm{loc}},H]=0$, the expectation value $\ev*{H_{\mrm{loc}}}_t$ is conserved, i.e., $\Delta \ev*{H_{\mrm{loc}}}=0$, which leads to $\Delta \ev*{H_X}+\Delta \ev*{H_{B_X^h}}+\Delta \ev*{H_{B_X^c}}=-\Delta \ev*{H_Y}-\Delta \ev*{H_{B_Y}}$.
On the other hand, by definition, $W_X=\Delta \ev*{H_X+V_X+H_{B_X^h}+H_{B_X^c}}$, which reduces to $W_X=\Delta \ev*{H_X}+\Delta \ev*{H_{B_X^h}}+\Delta \ev*{H_{B_X^c}}$ because $\ev*{V_X}_t=0$.
Combining these relations, we obtain $W_X=-\Delta \ev*{H_Y+H_{B_Y}}$.

\subsection{Third property: $\eta_X'=1-\omega_c/\omega_h$}
The third property is that the apparent efficiency is exactly given by $\eta_X'=1-\omega_c/\omega_h$.
To show this, we note that $N\coloneqq n^{B_X^h}+n^{B_X^c}+\dyad{1}_X+\dyad{2}_X$ is conserved, $[N,H]=0$, where $n^\nu\coloneqq \dyad{1}_\nu$ and $\ket1_\nu$ denotes the excited state of qubit $\nu$.
In the steady cycle, $\Delta \ev*{\dyad{1}_X}=\Delta \ev*{\dyad{2}_X}=0$, and hence $0=\Delta \ev{N}=\Delta \ev*{n^{B_X^h}}+\Delta \ev*{n^{B_X^c}}$.
Since $\sigma_z^\nu=2n^\nu-\mbm{1}$, the heat flowing into each bath is given by $Q_X^h=\omega_h \Delta \ev*{n^{B_X^h}}$ and $Q_X^c=\omega_c \Delta \ev*{n^{B_X^c}}$.
Combining these relations with $W_X=Q_X^h+Q_X^c$, which follows from the first law and $\Delta E_X=0$, we obtain $\eta_X'=1+Q_X^c/Q_X^h=1-\omega_c/\omega_h$.
Consequently, the apparent efficiency reaches or exceeds the Carnot efficiency, $\eta_X'\ge \eta_C$, if and only if $\beta_c \omega_c\le \beta_h \omega_h$.

\section{Propositions}\label{sec:S.prop}
In this section, $S(A)\coloneqq-\tr[\rho_A\ln\rho_A]$ denotes the von Neumann entropy of the reduced state $\rho_A$, and the mutual information and the conditional mutual information are defined as in the main text without the time subscript.

\begin{proposition}\label{prop:Strang}
  Let
  \begin{equation}
      U=\exp\!\left[-ihH_0-i\sqrt h\,(V_X+V_Y)\right]\quad\text{and}\quad U^{\rm Str}=e^{-ihH_0/2}e^{-i\sqrt h(V_X+V_Y)}e^{-ihH_0/2}
  \end{equation}
  be the unitary operator and its Strang splitting, respectively.
  Then, the following estimate holds:
\begin{equation}\label{eq:S.prop.Strang}
  \lVert U-U^{\rm Str}\rVert_\infty=O(h^2).
\end{equation}
Here, $\lVert\cdot\rVert_\infty$ denotes the operator norm.
\end{proposition}
\begin{proof}
Set
\begin{equation}
	V_{\rm tot}\coloneqq V_X+V_Y,
  \qquad
	A\coloneqq -ihH_0,
  \qquad
  B\coloneqq -i\sqrt h\,V_{\rm tot}.
\end{equation}
Then,
\begin{equation}
	U=e^{A+B},
  \qquad
  U^{\rm Str}=e^{A/2}e^Be^{A/2}.
\end{equation}
We temporarily introduce $P\coloneqq A/2$ and $Q\coloneqq B$.
Applying the Baker--Campbell--Hausdorff (BCH) formula to the first two factors gives, up to commutators of degree three,
\begin{equation}
  Z\coloneqq \log(e^Pe^Q)
  =P+Q+\frac12[P,Q]
  +\frac1{12}[P,[P,Q]]
  +\frac1{12}[Q,[Q,P]]
  +O_{\rm Lie}(4),
\end{equation}
where $O_{\rm Lie}(n)$ denotes nested commutators of homogeneous degree $n$ or higher.
Applying the BCH formula once more to $e^Ze^P$ gives
\begin{equation}
  \log(e^Ze^P)
  =Z+P+\frac12[Z,P]
  +\frac1{12}[Z,[Z,P]]
  +\frac1{12}[P,[P,Z]]
  +O_{\rm Lie}(4).
\end{equation}
Up to degree three, only the following commutators are needed:
\begin{align}
  [Z,P]&=-[P,Q]-\frac12[P,[P,Q]]+O_{\rm Lie}(4),\\
  [Z,[Z,P]]&=-[P,[P,Q]]-[Q,[P,Q]]+O_{\rm Lie}(4),\\
  [P,[P,Z]]&=[P,[P,Q]]+O_{\rm Lie}(4).
\end{align}
Substituting them, we explicitly see that the degree-two commutator $[P,Q]$ cancels:
\begin{equation}
	\log(e^Pe^Qe^P)
  =2P+Q
  -\frac16[P,[P,Q]]
  -\frac16[Q,[P,Q]]+R_5.
\end{equation}
Here, the remainder $R_5$ starts at degree five.
This follows from the symmetry $e^{-P}e^{-Q}e^{-P}=(e^Pe^Qe^P)^{-1}$: the logarithm changes sign under $(P,Q)\mapsto(-P,-Q)$, so that all terms of even homogeneous degree vanish, and the remainder after degree three starts at degree five.
Restoring $P=A/2$ and $Q=B$, we obtain
\begin{equation}
  \log U^{\rm Str}
  =A+B
  -\frac1{24}[A,[A,B]]
  +\frac1{12}[B,[B,A]]+R_5.
\end{equation}
The powers of $h$ can now be read off without neglecting any commutators.
First,
\begin{align}
  [B,A]=(-i\sqrt h)(-ih)[V_{\rm tot},H_0]=-h^{3/2}[V_{\rm tot},H_0]=h^{3/2}[H_0,V_{\rm tot}],
\end{align}
and therefore
\begin{align}
  [B,[B,A]]=[-i\sqrt h\,V_{\rm tot},-h^{3/2}[V_{\rm tot},H_0]]=ih^2[V_{\rm tot},[V_{\rm tot},H_0]].
\end{align}
Likewise,
\begin{align}
  [A,B]&=(-ih)(-i\sqrt h)[H_0,V_{\rm tot}]
   =-h^{3/2}[H_0,V_{\rm tot}],\\
  [A,[A,B]]
  &=[-ihH_0,-h^{3/2}[H_0,V_{\rm tot}]]=ih^{5/2}[H_0,[H_0,V_{\rm tot}]].
\end{align}
In particular, using $\lVert[C,D]\rVert_\infty\leq2\lVert C\rVert_\infty\lVert D\rVert_\infty$, we obtain
\begin{align}
  \lVert[B,[B,A]]\rVert_\infty
  &\leq4h^2\lVert V_{\rm tot}\rVert_\infty^2\lVert H_0\rVert_\infty,\\
  \lVert[A,[A,B]]\rVert_\infty
  &\leq4h^{5/2}\lVert H_0\rVert_\infty^2\lVert V_{\rm tot}\rVert_\infty.
\end{align}
Every nonvanishing Lie monomial of degree five contains at least one $A$, since a nested commutator consisting only of $B$ vanishes.
Hence, its lowest possible order in $h$ is $h(\sqrt h)^4=h^3$.
The analyticity of the BCH series near the identity in finite dimensions then yields $\lVert R_5\rVert_\infty=O(h^3)$.
We define the logarithmic defect
\begin{equation}
	E_h\coloneqq \log U^{\rm Str}-(A+B)
  =\frac1{12}[B,[B,A]]
   -\frac1{24}[A,[A,B]]+R_5.
\end{equation}
The above estimates imply $\lVert E_h\rVert_\infty=O(h^2)$.
Finally, the Duhamel formula gives
\begin{align}
  U^{\rm Str}-U
  &=e^{A+B+E_h}-e^{A+B}\notag\\
  &=\int_0^1
    e^{(1-s)(A+B+E_h)}E_h e^{s(A+B)}\dd{s}.
\end{align}
Note that both exponentials in the integrand are unitary.
Hence,
\begin{equation}
	\lVert U^{\rm Str}-U\rVert_\infty
  \leq\lVert E_h\rVert_\infty=O(h^2),
\end{equation}
which proves Eq.~\eqref{eq:S.prop.Strang}.
\end{proof}

\begin{proposition}\label{prop:chain}
  For any full-rank state $\rho_{ABC}$ and any full-rank states $\sigma_B$ and $\sigma_C$, the quantum relative entropy satisfies
  \begin{align}\label{eq:S.prop.chain}
    D(\rho_{ABC}\|\rho_A\otimes \sigma_B\otimes \sigma_C)
  =D(\rho_{AB}\|\rho_A\otimes\sigma_B)+D(\rho_{ABC}\|\rho_{AB}\otimes\sigma_C).
  \end{align}
  This is Eq.~(\MainChain) in the main text.
\end{proposition}
\begin{proof}
\begin{align}
  (\mathrm{rhs})&=[-S(AB)+S(A)-\tr[\rho_B\ln\sigma_B]]+[-S(ABC)+S(AB)-\tr[\rho_C\ln\sigma_C]]\notag\\
  &=-S(ABC)+S(A)-\tr[\rho_B\ln\sigma_B]-\tr[\rho_C\ln\sigma_C]\notag\\
  &=(\mathrm{lhs}).
\end{align}
\end{proof}

\begin{proposition}\label{prop:mutual}
  For any full-rank state $\rho_{ABC}$ and any full-rank state $\sigma_B$, the mutual information and the conditional mutual information satisfy
  \begin{align}
    D(\rho_{ABC}\|\rho_{AC}\otimes \sigma_B)-D(\rho_{AB}\|\rho_A \otimes \sigma_B)=I(B:C|A), \label{eq:S.prop.mutual1}
    \\
    I(AC:B)-I(A:B)=I(B:C|A).\label{eq:S.prop.mutual2}
  \end{align}
\end{proposition}
\begin{proof}
Equation~\eqref{eq:S.prop.mutual1} follows from
\begin{align}
  (\mathrm{lhs})&=[-S(ABC)+S(AC)-\tr[\rho_B\ln\sigma_B]]-[-S(AB)+S(A)-\tr[\rho_B\ln\sigma_B]]\notag\\
  &=S(AC)+S(AB)-S(A)-S(ABC)\notag\\
  &=(\mathrm{rhs}).
\end{align}
Equation~\eqref{eq:S.prop.mutual2} follows from
\begin{align}
  (\mathrm{lhs})&=D(\rho_{ABC}\|\rho_{AC}\otimes \rho_B)-D(\rho_{AB}\|\rho_A \otimes \rho_B)\notag\\
  &=(\mathrm{rhs}),
\end{align}
where we used Eq.~\eqref{eq:S.prop.mutual1} with $\sigma_B=\rho_B$.
\end{proof}

\begin{proposition}\label{prop:Mmutual}
  The conditional multipartite mutual information $I(A_1:\dots :A_M|B)\coloneqq \sum_{n=1}^M[S(A_nB)-S(B)]-[S(A_1\dots A_MB)-S(B)]$ satisfies, for any full-rank states $\sigma_{A_1},\dots,\sigma_{A_M}$,
  \begin{align}
    I(A_1:\dots :A_M|B)
    =D(\rho_{A_1\dots A_MB}\| \sigma_{A_1}\otimes \dots  \otimes \sigma_{A_M}\otimes \rho_B)
    -\sum_{n=1}^M D(\rho_{A_nB}\| \sigma_{A_n}\otimes \rho_B).\label{eq:S.prop.Mmutual}
  \end{align}
\end{proposition}
\begin{proof}
\begin{align}
  (\mathrm{rhs})&=\qty[-S(A_1\dots A_M B)+S(B)-\sum_{n=1}^M \tr[\rho_{A_n}\ln\sigma_{A_n}]]\notag\\
  &-\sum_{n=1}^M\qty[-S(A_nB)+S(B)-\tr[\rho_{A_n}\ln\sigma_{A_n}]]\notag\\
  &=\sum_{n=1}^M[S(A_nB)-S(B)]-[S(A_1\dots A_MB)-S(B)]\notag\\
  &=(\mathrm{lhs}).
\end{align}
\end{proof}

\begin{proposition}\label{prop:Mmutual.nonneg}
  The conditional multipartite mutual information is nonnegative: $I(A_1:\dots :A_M|B)\geq 0$.
\end{proposition}
\begin{proof}
The strong subadditivity of the von Neumann entropy,
\begin{align}
  S(PQR)+S(R)\le S(PR)+S(QR),
\end{align}
can be written as $S(PQR)-S(R)\le [S(PR)-S(R)]+[S(QR)-S(R)]$.
Applying this inequality repeatedly with $R=B$, we obtain
\begin{align}\label{eq:S.prop.SSA}
  S(A_1\dots A_M B)-S(B)&\le [S(A_1 B)-S(B)]+[S(A_2\dots A_M B)-S(B)]\notag\\
  &\le  [S(A_1 B)-S(B)]+[S(A_2 B)-S(B)]+[S(A_3\dots A_M B)-S(B)]\notag\\
  & \dots\notag\\
  &\le \sum_{n=1}^M [S(A_n B)-S(B)],
\end{align}
and $I(A_1:\dots :A_M|B)\ge 0$ follows.
\end{proof}